\PassOptionsToPackage{table,xcdraw}{xcolor}
\documentclass[11pt,a4paper]{article}
\pdfoutput=1

\makeatletter
\def\@fpheader{}
\makeatother

\usepackage{jheppub}
\usepackage{gensymb}
\DeclareSymbolFont{matha}{OML}{txmi}{m}{it}
\DeclareMathSymbol{\varv}{\mathord}{matha}{118}
\usepackage{amsmath}
\usepackage{amssymb}
\usepackage{graphicx}
\usepackage{subfigure}
\usepackage{amsfonts}
\usepackage{pstricks}
\usepackage{bm}
\usepackage{pbox}
\usepackage{placeins}
\usepackage{booktabs}
\usepackage[T1]{fontenc}
\usepackage{footnote}
\usepackage{pdfpages}
\usepackage{hhline}
\usepackage{multirow}
\usepackage{multicol}
\usepackage{enumitem}
\usepackage[toc,page]{appendix}
\allowdisplaybreaks
\usepackage{comment}
\usepackage{float}
\usepackage{slashed}
\usepackage{xcolor}
\usepackage{textcomp}
\usepackage{multirow}
\usepackage[numbers]{natbib}
\usepackage{notoccite}
\usepackage{indentfirst}
\usepackage{jheppub}
\usepackage{gensymb}
\DeclareSymbolFont{matha}{OML}{txmi}{m}{it}
\DeclareMathSymbol{\varv}{\mathord}{matha}{118}
\usepackage{amsmath}
\usepackage{array}
\usepackage{amssymb}
\usepackage{graphicx}
\usepackage{subfigure}
\usepackage{pstricks}
\usepackage{bm}
\usepackage{pbox}
\usepackage{placeins}
\usepackage{booktabs}
\usepackage[T1]{fontenc}
\usepackage{footnote}
\usepackage{pdfpages}
\usepackage{hhline}
\usepackage{multirow}
\usepackage{multicol}
\usepackage{enumitem}
\usepackage[toc,page]{appendix}
\allowdisplaybreaks
\usepackage{comment}
\usepackage{float}
\usepackage{slashed}
\usepackage{xcolor}
\usepackage{textcomp}
\usepackage{multirow}
\usepackage[numbers]{natbib}
\usepackage{notoccite}
\usepackage{soul}
\usepackage{extarrows}

\usepackage{physics}
\usepackage{comment}
\usepackage{dsfont}
\usepackage{blindtext}
\usepackage{csquotes}
\usepackage{soul}
\usepackage[none]{hyphenat}
\usepackage{indentfirst}
\DeclareUnicodeCharacter{0304}{ }
\usepackage{rotating}
\usepackage{tabularx}
\usepackage{extarrows}
\usepackage{physics}
\usepackage{comment}
\usepackage{dsfont}
\usepackage{blindtext}
\usepackage{csquotes}
\usepackage[none]{hyphenat}
\DeclareUnicodeCharacter{0304}{ }
\usepackage{rotating}
\usepackage{tabularx}
\usepackage{booktabs} 

\usepackage[many]{tcolorbox}
\definecolor{fg}{RGB}{34,139,34}

\renewcommand{\thetable}{\Roman{table}}

\def\figureautorefname~#1\null{Fig.\,#1\null}
\def\equationautorefname~#1\null{Eq.\,(#1)\null}
\def\tableautorefname~#1\null{Tab.\,#1\null}
\definecolor{MyDarkBlue}{rgb}{0.1, 0.1, 0.8} 
\definecolor{MyLightBlue}{rgb}{0.22,0.51,0.9}
\definecolor{MyGreen}{rgb}{0.0, 0.5, 0.0}
\definecolor{BrickRed}{rgb}{0.8, 0.25, 0.33}

\RequirePackage{hyperref}
\hypersetup{colorlinks=true, citecolor=MyGreen,linkcolor=BrickRed, urlcolor=MyLightBlue}

\title{\bf Large Neutrino Magnetic Moments from Inverse Seesaw with Novel Horizontal Symmetry}
\author[a]{K.S. Babu,}
\author[a,b,1]{Ajay Kaladharan\note{Corresponding author.}}
\affiliation[a]{Department of Physics, Oklahoma State University, Stillwater, OK 74078, USA}
\affiliation[b]{International Centre for Theoretical Physics Asia-Pacific, University of Chinese Academy of Sciences, 100190 Beĳing, China}
\emailAdd{babu@okstate.edu}\emailAdd{kaladharan.ajay@ucas.ac.cn}

\abstract{We propose a novel $SU(2)_N$ horizontal symmetry acting on two singlet neutrinos utilized in the inverse seesaw mechanism for neutrino mass generation that also induces large neutrino transition magnetic moments. In the limit of $SU(2)_N$ symmetry, the two singlet neutrinos $N_i$ possess a large transition magnetic moment, but no mass. This magnetic moment is transferred to the active neutrinos via $\nu-N$ mixing, which can lead to transition moments among active neutrinos as large as $10^{-11}\,\mu_B$. The $SU(2)_N$ symmetry can be a genuine gauge symmetry or a softly broken global symmetry.  We also present a realization of this idea with a discrete subgroup of $SU(2)_N$, chosen to be the quaternion group $Q_4$. A small Majorana mass term for the $N$ fields needed for the successful implementation of the inverse seesaw mechanism has a natural  origin as one-loop radiative correction in this setup. A new horizontal doublet of charged scalars $(\eta_1^+,\,\eta_2^+)$ and a vector-like charged lepton $E$ are predicted in the minimal model with masses of order TeV. Generalizations of the model where the new particles are $SU(2)_L$ doublets are explored, which can also provide a stable dark matter candidate in a neutral scalar or fermion.
}

\begin{document}
\maketitle

\begin{sloppypar}

\newpage

\section{Introduction}
\label{sec:intro}
Observations of neutrino oscillations with solar~\cite{Davis1994ARO,Super-Kamiokande:1998qwk,
SNO:2002tuh}, atmospheric~\cite{Super-Kamiokande:1998kpq,IceCube:2014flw}, reactor~\cite{DayaBay:2012fng,RENO:2012mkc,DoubleChooz:2011ymz}, and  accelerator~\cite{T2K:2011ypd,MINOS:2006foh,NOvA:2019cyt} neutrinos have firmly established  that neutrinos have small but non-vanishing masses. Accommodating such masses requires physics beyond the Standard Model (BSM). Although neutrinos have no direct coupling to the photon, quantum corrections will inevitably induce such couplings, bestowing neutrinos with electromagnetic properties such as magnetic moments $\mu_\nu$. If neutrinos are Majorana fermions, only transition magnetic moments of the type $\mu_{\nu_e\nu_\mu}$ are allowed, while for Dirac neutrinos diagonal moments are also allowed. BSM theories that explain the origin of neutrino mass typically will also lead to nonzero neutrino magnetic moments, since the mass and the magnetic moment operators have the same chirality-flipping structure. In generic BSM theories for neutrino masses, the magnetic moments are closely tied to
the neutrino masses, which makes them too small to be observable.  New symmetries acting on the neutrinos can enhance the magnetic moments while being consistent with small neutrino masses~\cite{Voloshin:1987qy,Babu:1989wn,Barr:1990um,Pages:2025odc}. In this paper, we propose and explore a novel $SU(2)_N$ horizontal symmetry acting on two singlet neutrinos $N_i$ that take part in the inverse seesaw mechanism for neutrino mass generation and show that the proposed models can naturally lead to large transition magnetic moments for the active neutrinos while being consistent with small neutrino masses. 

Sizable neutrino magnetic moments would have broad implications in particle physics, astrophysics, and cosmology. 
Interestingly, the search for the neutrino magnetic moment began even before neutrinos were first observed. In 1954, Cowan, Reines and Harrison set a limit of $10^{-7}\,\mu_B$~\cite{PhysRev.96.1294} ($\mu_B = e \hbar/(2 m_e)$ is the Bohr magneton) using reactor neutrino data from experiments searching for the electron neutrino, which was subsequently improved in 1957 to $\mu_{\nu_e} \leq 10^{-9} \mu_B$~\cite{Cowan:1957pp}. The neutrino magnetic moment is most sensitive to low-threshold  experiments such as reactor neutrinos, owing to the enhancement in the differential cross section $(d\sigma_{\rm mag}/dT) \propto 1/T$, where $T$ is the recoil energy of the target nucleon/electron, which is absent in the usual weak interaction cross section (for a review, see e.g. Ref.~\cite{Giunti:2024gec}).  Reactor experiments~\cite{Vidyakin:1992nf,Derbin:1993wy,TEXONO:2006xds,Beda:2012zz} therefore provide sensitive probes of the $\nu_e$ magnetic moment, with the GEMMA experiment~\cite{Beda:2012zz} quoting a  stringent bound of $\mu_{\nu_e}<2.9 \times 10^{-11} \mu_B$. Significant constraints on the neutrino magnetic moments can also arise from astrophysical observations such as stellar evolution~\cite{Viaux:2013hca,Viaux:2013lha,Capozzi:2020cbu,Raffelt:1999tx,Akhmedov:2022txm,Kopp:2022cug} and  supernova dynamics~\cite{Barbieri:1988nh,Notzold:1988kz,
Lattimer:1988mf,
Nussinov:1987zr,
Akhmedov:1992ea, Athar:1995cx, Nunokawa:1998vh,Ahriche:2003wt,Akhmedov:2003fu,Ando:2002sk,Jana:2022tsa}. The most stringent limit on $\mu_\nu$ arises from stellar cooling. A sizable neutrino magnetic moment can lead to plasmon decay inside stars, $\gamma^* \rightarrow \overline{\nu} + \nu$, which would delay helium ignition, leading to anomalous cooling of stars. The absence of such effects in observations leads to a stringent bound of $\mu_\nu<1.2 \times 10^{-12} \mu_B$~\cite{Capozzi:2020cbu} on the neutrino magnetic moments, which applies to all three flavors, and for Majorana as well as Dirac neutrinos.\footnote{This bound may be evaded if neutrinos acquire medium-dependent masses so that the plasmon decay is kinematically forbidden inside stars.} There are also cosmological constraints on $\mu_\nu$, which are somewhat weaker,  of $\mathcal{O}(10^{-10}\mu_B)$~\cite{Vassh:2015yza,Li:2022dkc,Carenza:2022ngg,Grohs:2023xwa}. This bound arises primarily from the BBN data, as the neutrino magnetic moment could modify the neutrino decoupling from the electron/photon plasma in the early universe. In dark matter direct detection experiments, the neutrino magnetic moment can enhance the scattering of solar neutrinos with electrons or nuclei.  Experiments such as LUX-ZEPLIN~\cite{LZ:2022lsv,LZ:2023poo}, XENONnT~\cite{XENON:2020rca, XENON:2022ltv}, and PandaX-4T~\cite{PandaX:2024cic} place bounds on the neutrino magnetic moment at the $\mathcal{O}(10^{-11} \mu_B)$ level.  Furthermore, a  large neutrino dipole moment could have observational consequences in neutrino scattering experiments~\cite{Beda:2012zz, Borexino:2017fbd, CONUS:2022qbb}, in collider experiments~\cite{Boyarkin:2014hva,Frigerio:2024jlh,Brdar:2025iua}, as well as in ultra-high energy neutrino detectors such as IceCube~\cite{Brdar:2023cub}.
Observation of a nonzero neutrino magnetic moment would provide valuable insight into the origin of the mass and the and CP properties of neutrinos~\cite{Schechter:1981hw,Nieves:1981zt,Kayser:1982br,Kayser:1984ge}. They may also shed light on whether neutrinos are Dirac or Majorana particles~\cite{deGouvea:2022znk}, with an observation at the level of $\mu_\nu \sim \mathcal{O}(10^{-12}\,\mu_B)$ strongly suggestive of the  Majorana nature of neutrinos~\cite{Bell:2005kz}. 

If the Standard Model is extended to include right-handed neutrinos so that nonzero Dirac masses can be generated analogous to the charged fermions, the induced $\mu_\nu$  becomes proportional to the neutrino mass, which is of order $10^{-19} \mu_B$~\cite{Fujikawa:1980yx}, well below the experimental sensitivity. In the seesaw model for small Majorana neutrino masses, this value is even smaller~\cite{Giunti:2014ixa}. A major challenge for generating large neutrino magnetic moments is that the loop diagrams that induce them would also induce neutrino masses once the photon line from these diagrams is removed. A generic estimation of the induced $m_\nu$ arising from such diagrams is given by
\begin{equation}
m_\nu \sim \frac {\mu_\nu}{\mu_B} \frac {M^2}{2 m_e},
\label{eq:mnu_munu}
\end{equation}
where $M$ generically stands for the masses of the heavy charged particles running inside the loop. The current experimental constraints require the masses of the heavy charged particles $M$ to be at least $\mathcal{O} (100\,\rm{GeV})$; in this case, achieving a neutrino transition magnetic moment of $\mathcal{O}(10^{-11}\,\mu_B)$ would lead to a neutrino mass of $m_\nu\sim 0.1\,\rm{MeV}$, which is about six orders of magnitude too large.

New symmetries acting on the neutrinos can help with generating large magnetic moments while preserving the smallness of their masses. Prominent among them is the Voloshin $SU(2)_\nu$ symmetry~\cite{Voloshin:1987qy}, under which $(\nu^c,\,\nu)$ form a doublet where $\nu^c$ is the conjugate of the right-handed neutrino. With such a symmetry, owing to the Lorentz structure of the mass term, $m_\nu\, \nu^{c\,T} C \nu$, which  is symmetric under the exchange $\nu^c \leftrightarrow \nu$, $m_\nu$ transforms as a triplet of $SU(2)_\nu$. The neutrino magnetic moment operator, $\mu_\nu \, \nu^{c\, T} \sigma_{\alpha \beta} \, \nu F^{\alpha \beta}$, is antisymmetric under $\nu^c \leftrightarrow \nu$ exchange and thus belongs to a singlet of $SU(2)_\nu$. Consequently, in the $SU(2)_\nu$ symmetric limit a neutrino magnetic moment is admissible, but a mass term is not. While this is an elegent idea, its implementation is rather difficult~\cite{Barbieri:1988fh} as the $SU(2)_\nu$ does not commute with the Standard Model gauge symmetry. In addition, for the case of Dirac neutrinos, electroweak corrections can cause the  magnetic moment operator to induce an effective neutrino mass, which limits the maximum achievable neutrino magnetic moment to~$\mathcal{O}(10^{-15}\,\mu_B)$ in the absence of severe fine-tuning~\cite{Bell:2005kz}.

It has been suggested that replacing the Voloshin $SU(2)_\nu$ symmetry by a horizontal $SU(2)_H$ symmetry acting on two families of leptons can enhance the transition magnetic moments of the neutrinos to as large as the current experimental limit~\cite{Babu:1989wn}. Models based on this idea have been extensively studied~\cite{Babu:1989px,Babu:1990wv,Lindner:2017uvt,Babu:2020ivd,Babu:2021jnu}.
In fact a non-Abelian subgroup of the $SU(2)_H$ is sufficient for this purpose~\cite{Babu:1989px,Leurer:1989hx,Chang:1990uga,Chang:1991ri}.

Another promising approach employs a spin symmetry argument to enhance neutrino magnetic moments~\cite{Barr:1990um,Barr:1990dm,Babu:1992vq}. In this mechanism, the magnetic moment $\mu_\nu$ arises from the effective $\gamma W^+ S^-$ vertex at the two-loop level, where $S^-$ denotes a charged scalar. When the photon line is removed from the two-loop diagram to obtain neutrino mass, a spin-1 to spin-0 transition is needed, where only the longitudinal component of the gauge boson contributes, leading to a suppression factor of $m_\ell^2/m_W^2$. For typical models that realize this spin-symmetry mechanism, the parameter space enhancing large neutrino magnetic moments are heavily constrained by the LHC searches~\cite{Babu:2020ivd}; however, transition magnetic moments of roughly $\mathcal{O}(10^{-12}\,\mu_B)$ can be obtained using this mechanism. Recently, a new mechanism using $SU(2)_L$ symmetry of the weak interaction has been proposed as a way to enhance $\mu_\nu$~\cite{Pages:2025odc}, where the magnetic moment arises from the $W_3$-component of the photon. If the photon from such a diagram is removed to obtain $m_\nu$, the diagram would vanish owing to $SU(2)_L$ invariance. Challenges in implementing this idea related to $SU(2)_L$ breaking have been noted in Ref.~\cite{Fajfer:2026gtz}, but the mechanism is an interesting and viable one. 

In this paper, we propose a novel $SU(2)_N$ horizontal symmetry acting on SM singlet neutrinos $N_i$ that take part in the inverse seesaw mechanism for neutrino masses~\cite{Mohapatra:1986bd}. Unlike in the $SU(2)_H$ models, which predict $m_e = m_\mu$ in the symmetric limit, here there is no such restriction on known fermion masses. In the $SU(2)_N$ symmetric limit, there is a transition magnetic moment connecting $N_1$ and $N_2$, which form a doublet of the symmetry group, but there is no mass  term allowed for these fields. This transition moment is transferred to the active neutrinos via $\nu-N$ mixing that arises naturally in this framework. The $SU(2)_N$ symmetry can be a genuine gauge symmetry, or it could be a softly broken global symmetry. We show that the transition magnetic moments of active neutrinos can be as large as $\mathcal{O}(10^{-11}\,\mu_B)$ in this framework, without conflicting with neutrino masses. The small Majorana mass for the $N$ fields needed for the successful implementation of the inverse seesaw mechanism is naturally explained in this framework as arising from one-loop radiative corrections. The minimal model of this class predicts a new horizontal doublet scalar $(\eta_1^+, \,\eta_2^+)$ and a singlet vector-like lepton $E$ having masses of order TeV. We also present a model where a non-Abelian subgroup of $SU(2)_N$, chosen to be the quaternion group $Q_4$, is sufficient to realize this mechanism. In extended models where the new particles are $SU(2)_L$ doublets, there are natural candidates for dark matter in either a neutral scalar or a neutral fermion.

The rest of the paper is structured as follows. 
In~\autoref{sec:model}, we present our model  and the mechanism for enhanced $\mu_\nu$ with the $SU(2)_N$ symmetry. While we focus on the case of softly broken global $SU(2)_N$ symmetry, we also present the case for it to be a genuine gauge symmetry. The minimal model, which employs an $SU(2)_L$ singlet fermion and scalars, is developed in detail, but we also present generalizations where the new particles are $SU(2)_L$ doublets. 
In~\autoref{sec:Q4}, we provide a realization of the mechanism using the discrete $Q_4$ symmetry, a subgroup of $SU(2)_N$. Finally, we summarize our findings in~\autoref{sec:summ}. Some numerical details related to the benchmark points are delegated to an Appendix.

\section{Inverse seesaw model with {\boldmath$SU(2)_N$} symmetry  for large {\boldmath$\mu_\nu$}}
\label{sec:model}

In this section, we outline the essential features of the models with an $SU(2)_N$ horizontal symmetry acting on the SM singlet sector. This symmetry helps to realize large neutrino magnetic moments while being compatible with small neutrino masses.

\subsection{Basic setup}
We adopt the inverse seesaw framework to generate small neutrino masses~\cite{Mohapatra:1986bd}. This framework introduces two sets of SM gauge-singlet fermions, which we denote by $\nu^c_i$ and $N_i$, both taken to be left-handed fields. For simplicity of discussion, we consider two generations of each, which mix with the three flavors active neutrinos $\nu_a$. The model has an $SU(2)_N$ symmetry which can either be a genuine gauge symmetry, or a softly broken global symmetry. 
The $N_i$ fields transform as a doublet under the $SU(2)_N$ symmetry while the $\nu^c_i$ fields and the active neutrinos  transform as singlets. With this minimal choice, the lightest active neutrino would remain massless, but this is not an essential feature of the model.  Extensions with three copies of $\nu^c_i$ and $N_i$ would generate a mass for all three active neutrinos.  The model also has an SM singlet scalar field $\phi$ which transforms as a doublet of $SU(2)_N$. This field is used to spontaneously break $SU(2)_N$ symmetry and to generate the $\nu-N$ mixing entries in the neutrino mass matrix. Thus, the basic model has the following field content relevant for neutrino mass generation with the transformation properties under $SU(3)_c \times SU(2)_L \times U(1)_Y \times (SU(2)_N)$ as indicated:
\begin{eqnarray}
&~&
\psi_a(1,2,-\frac{1}{2})({\bf 1}) =  \left(\begin{matrix}  \nu_a \cr \ell^-_a\end{matrix} \right), ~~\nu_i^c(1,1,0)({\bf 1}), ~~N(1,1,0)({\bf 2}) =  (N_1 ~~ N_2), \nonumber \\
&~&H(1,2,\frac{1}{2})({\bf 1})  = \left(\begin{matrix}  H^+ \cr H^0\end{matrix} \right) ,~~~ \phi(1,1,0)({\bf 2}) = (\phi_1 ~~\phi_2)~.
\label{eq:assign}
\end{eqnarray}
In the case of gauged $SU(2)_N$ a second pair of $N^\prime (1,1,0)({\bf 2})$ is needed to cancel the $SU(2)$ Witten anomaly~\cite{Witten:1982fp}. 
In~\autoref{eq:assign} the flavor indices take values $a=1-3$, while  $i=1,2$. $H$ is the SM Higgs doublet with its vacuum expectation value (VEV) denoted as $\left\langle H^0 \right\rangle = v \simeq 174$ GeV. The $\phi$ field acquires a VEV, which we denote  as
\begin{eqnarray}
\left \langle \phi \right\rangle  = (0 ~~u)~.
\label{eq:VEV-u}
\end{eqnarray}
This VEV structure can be realized by a gauge rotation in the case of gauged $SU(2)_N$, but it is also valid in the case of softly broken global $SU(2)_N$; see~\autoref{sec:magnetic} for details.

The Yukawa couplings and mass terms relevant for neutrino mass generation in the basic setup  are given by the Lagrangian\footnote{Under $SU(2)_N$ rotation by a unitary matrix $U$, the fields  $N$ and $\phi$ transform as $N \rightarrow N U$ and $\phi \rightarrow \phi\, U$.}
\begin{equation}
\mathcal{L} \supset y^D_{ai} \psi_a i\tau_2 H \nu^c_i + y_i \nu_i^c N i \tau_2 \phi^T+ y_i^\prime \nu_i^c N \phi^\dagger  + \frac{(M_R')_{ij}}{2} \nu^c_i \nu^c_j +h.c.\label{eq:nuc_N_int}
\end{equation}
Here again the flavor indices take values $a=1-3$, while $i=1,2$. The Lorentz contraction in the fermion bilinears in through the charge conjugation matrix $C$, which is not explicitly shown. Here $\tau_2$ is the second Pauli matrix representing $SU(2)_{L/N}$. 
The resulting neutrino mass matrix, in the basis
$\left\{ \nu, \nu^c,N \right\}$,  is given by\footnote{In the literature, the $(3,3)$ block of the neutrino mass matrix in~\autoref{eq:mass_mat} is typically denoted as $\mu$. Since we use $\mu$ to denote the neutrino magnetic moment in this work, we instead denote this block by $m_N$.}
\begin{equation}
M_\nu=\begin{pmatrix}
0 &m_D  &0  \\
m_D^T & M_R^\prime  & M_R  \\
0 & M_R^T  & m_N 
\end{pmatrix}.
\label{eq:mass_mat}
\end{equation}
Here $m_D = y_D\, v$ is a $3 \times 2$ matrix, and the $2 \times 2$ matrix $M_R$ is given by
\begin{equation}
M_R=\left( \begin{matrix}
y_1 u&\hspace{10pt}y_1^\prime u^* \\
y_2 u&\hspace{10pt}y_2^\prime u^*
\end{matrix} \right). \label{eq:MRprime}
\end{equation}
Note that the $(1,3)$ block of~\autoref{eq:mass_mat} is forbidden by the $SU(2)_N$ symmetry. The (3,3) block, denoted as $m_N$, is also disallowed by $SU(2)_N$ symmetry. However, this entry is induced as a one-loop radiative correction once a nonzero transition magnetic moment connecting $N_1$ and $N_2$ is induced, while the (1,3) block will remain zero, as will be shown  in~{\autoref{sec:magnetic}}. 

In the limit $m_N \ll m_D \ll M_R$ and $M_R^\prime \ll M_R$, the mass matrix~\autoref{eq:mass_mat} can be block-diagonalized by $M_{\rm{diag}}=V^T M_\nu V$, where the unitary matrix $V$ has an approximate form given by
\begin{equation}
V = \begin{pmatrix}
1 & 0 & \rho  \\
0 & 1 & 0 \\
-\rho^T & 0 & 1 
\end{pmatrix} + {\cal O}(\rho^2)~.
\label{eq:V}
\end{equation}
The block-diagonalization condition leads to the relation
\begin{equation}
\rho \simeq m_D M_R^{T^{-1}}~. 
\label{eq:rho}
\end{equation}
We shall assume that $|\rho_{ai}| \ll 1$, justifying an expansion in small $\rho$.
Note that the parameters  $\rho_{ai}$ also quantify the $\nu_a-N_i$ mixing, which are constrained phenomenologically to be small. 
The light $3 \times 3$ neutrino mass matrix is obtained, with the use of~\autoref{eq:rho}, as
\begin{equation}
m_{\nu}^{\rm{light}}\equiv m_{\nu}=\rho m_N \rho^T=m_D M_R^{T^{-1}}\, m_N \, M_R^{{-1}} m_D^T.
\label{eq:mass_SM_neut}
\end{equation} 
It is worth emphasizing that the mass term $m_N$ in~\autoref{eq:mass_mat} is forbidden in the $SU(2)_N$-symmetric limit, and arises only as a one-loop quantum correction in the process of inducing neutrino magnetic moments. This naturally explains the smallness of the light neutrino mass within this framework. The light neutrino mass matrix $m_\nu$ can be diagonalized by a unitary transformation:
\begin{equation}
U_{\rm{PMNS}}^\dagger\, m_{\nu} \, U_{\rm{PMNS}}=m_{\nu}^d,
\end{equation}
where $U_{\rm{PMNS}}$ is the leptonic mixing matrix~\cite{Pontecorvo:1967fh, Maki:1962mu} and $m_\nu^d= {\rm diag}.(m_1,\,m_2,\,m_3$) with $m_i$ being the mass eigenvalues. In our numerical analysis, we shall assume that $M_R' = 0$ for simplicity. This simplification, which suppresses $\nu^c-N$ mixing, is not crucial for the validity of the results we present.

\subsection{Inducing large neutrino magnetic moments}
\label{sec:magnetic}

Now we turn to generating sizable neutrino magnetic moments in the basic framework. This is achieved by adding new charged particles to the model. These particles induce a transition magnetic moment for the $N$ fields, which can be parametrized as 
\begin{equation}
\mathcal{L}_{\rm{mag}}^N=\frac 12 \mu_{N_{ij}} N_i C \sigma^{\mu \nu}N_j F_{\mu \nu},
\end{equation}
where $\mu_N$ is  a $2 \times 2$ antisymmetric matrix, $F^{\mu \nu}$ is the electromagnetic field strength tensor, $C$ is the charge conjugation matrix, and $\sigma^{\mu \nu}=\frac 12 \left[ \gamma^\mu, \gamma^\nu \right]$, with $\gamma^\mu$ being the Dirac gamma matrices. The full magnetic moment matrix in the  basis $\left\{ \nu, \nu^c,N \right\}$ can be expressed as
\begin{equation}
\hat{\mu}=\mathrm{diag}\left( 0,0,\mu_N \right).
\end{equation}
Owing to $\nu-N$ mixing, parametrized through the mixing matrix $V$ of~\autoref{eq:V}, the active neutrinos obtain a magnetic moment given by
\begin{equation}
\mu_\nu^{\rm{light}} \equiv \mu_\nu=\rho \mu_N \rho^ T = m_D M_R^{{T}^{-1}}\, \mu_N \, M_R^{-1} m_D^T.
\label{eq:mag_SM_neut}
\end{equation}
In the $SU(2)_N$-symmetric limit, the flavor-antisymmetric $\mu_N$ of~ \autoref{eq:mag_SM_neut} is allowed, but the flavor-symmetric $m_N$ appearing in the light neutrino mass matrix $m_\nu$ of~\autoref{eq:mass_SM_neut} is forbidden. This is the essence of the mechanism for enhanced neutrino magnetic moment in the proposed models, which are consistent with small neutrino masses.

The new charged particles introduced to the basic model for inducing large $\mu_\nu$ are taken to be a scalar doublet $\eta$ and a vector-like fermion singlet of $SU(2)_N$. Their quantum numbers under $SU(2)_L \times U(1)_Y \times (SU(2)_N)$ are taken to be
\begin{equation}
\eta(a,b)({\bf 2}),~~~~~~E(a, -b)({\bf 1})~.
\label{eq:eta}
\end{equation}
Here the $SU(2)_L$ representation $a$ and the hypercharge $b$ are left free for generality. $(a,b) = (1,1)$ is the simplest possibility, leading to the new particles being weak singlet scalars  $\eta = (\eta_1^+, \eta_2^+)$ and a fermion singlet $E^-$. Note that this choice has no particle with exotic electric charge, which could have created cosmological problems. The next simplest possibility is the choice $(a,b) = (2, \frac{1}{2})$, in which case the scalar and fermion fields are weak doublets. The weak doublet model has an attractive feature that it provides the neutral component of the doublet as a dark matter candidate, either from the scalar sector or from the fermion sector. Models with these two choices of quantum numbers are developed in the subsequent sections. Other choices of the quantum numbers $(a,b)$ are also possible, but we do not attempt to analyze such extended models here.

The $SU(2)_N$ symmetry in our framework can be realised in three ways: (i) as a spontaneously broken gauged symmetry, (ii) as a spontaneously broken global symmetry, or (iii) as a softly broken global symmetry. 
Case (i) is developed in~\autoref{sec:gauged}, but its essential phenomenology can be  inferred from the study of case (iii) that is carried out in detail in~\autoref{sec:su2L_singlet} and~\autoref{sec:su2_L_doublet}. In case (ii), spontaneous breaking of the global $SU(2)_N$ symmetry would give rise to three massless Goldstone bosons (Majorons) denoted as $J_\alpha$. These Majorons would remain in thermal equilibrium with the SM plasma down to the BBN temperatures through interaction  processes such as $JJ \leftrightarrow \nu \bar{\nu}$ mediated by intermediate $\nu^c$ states.\footnote{Ignoring the tiny $m_N$ terms in the full neutrino mass matrix $M_\nu$ of~\autoref{eq:mass_mat}, it is clear that the combination $(\rho \nu + N)$ forms a Dirac fermion with $\nu^c$. The Majorons  $J_\alpha$ have interactions of the type $J_\alpha \nu^c N$, which contain the term $\rho J_\alpha \nu^c \nu$. It is this coupling that leads to the process $ JJ \leftrightarrow \nu \overline{\nu}$.}
This would result in an extra contribution of $\Delta N_{\rm eff} = 12/7$ to the effective number of neutrino species, which is incompatible with current measurements of $N_{\rm {eff}}$~\cite{Planck:2018vyg, ACT:2020gnv, SPT-3G:2021wgf}. Avoiding this constraint would require the Majorons to decouple from the thermal plasma at temperatures well above the  BBN temperature, which in turn would necessitate a very small mixing parameter $\rho$ between $\nu$ and $N$. Such small mixings would suppress the  neutrino magnetic moment of the active neutrinos. We therefore do not consider option (ii) in our subsequent discussions. In~\autoref{sec:su2L_singlet} and  in~\autoref{sec:su2_L_doublet} we focus on option (ii) wherein $SU(2)_N$ is taken to be a softly broken global symmetry. 

\subsection{Model with \boldmath{$SU(2)_L$} singlet fields}
\label{sec:su2L_singlet}

Here we choose the quantum numbers of the charged sector fields used to induce neutrino magnetic moments to be $(a,b) = (1,1)$; see~\autoref{eq:eta}. This corresponds to the new fields transforming under $SU(2)_L \times U(1)_Y \times (SU(2)_N)$ as
\begin{equation}
    \eta \equiv \left( \begin{matrix}
\eta_1^+ &
\eta_2^+
\end{matrix} \right) \equiv (1,1)({\bf 2}), \quad  E \equiv (1,-1)({\bf 1}).
\label{eq:QN_singlet}
\end{equation}
Here $E$ is a vector-like lepton. The Yukawa couplings/mass term involving these fields is given by the Lagrangian
\begin{align}
    \mathcal{L} &\supset m_E E E^c + f  N i \tau_2 \eta^{T} E+f^\prime N  \eta^* E^c + \tilde{m}_e\, e^c E  + \mathcal{Y}_e \psi E^c \tilde{H} +h.c. \nonumber \\
&= m_E E E^c + f (N_1 \eta_2^+ - N_2 \eta_1^+)E+ f^\prime\left(N_1 \eta_1^- + N_2 \eta_2^-  \right) E^c+\tilde{m}_e e^c E + ({\cal Y}_e v) e E^c + h.c.
\label{eq:Yuk_N_E_eta_singlet}
\end{align} 
Here $e$ and $e^c$ refer to the three families of leptons, $\tilde{H} = i \tau_2 H^*$, and in the ${\cal Y}_e$ term in the second line  we have inserted the VEV $v$ of $H^0$. The $\tilde{m}_e$ and the ${\cal Y}_e$ terms would lead to $(e-E)$ and $(e^c-E^c)$ mixings which help in the decay of the heavier $E$ into channels such as $E \to e+Z$, $E \to W^- + \nu$ and $E \to e+ h$ where $h$ is the SM Higgs boson. We shall choose these couplings to be sufficiently small to be consistent with lepton flavor violation constraints. They are assumed to be large enough for the prompt decays of $E$ produced at colliders. This will also ensure that $E$ is cosmologically unstable and thus not problematic.

The scalar potential of the model involving the $(H, \phi,\eta)$ fields  is given by 
\begin{eqnarray}
V_{\rm{scalar}} &=& -m_H^2 H^\dagger H - m^2_\phi \, \phi \phi^\dagger + m^2_\eta \, \eta \eta^\dagger  +\lambda_H (H^\dagger H)^2 +\lambda_\phi( \phi \phi^\dagger)^2+
\lambda_\eta(\eta \eta^\dagger)^2 \nonumber \\
&+& \lambda( \eta \phi^\dagger)(\phi \eta^\dagger) +\lambda^\prime\left\{ (\eta^* \phi^T)(\eta i\tau_2 \phi^T)+\rm{h.c} \right\} + 
\lambda_{H\phi}(H^\dagger H)(\phi \phi^\dagger)
 \nonumber \\
&+& \lambda_{H\eta} (H^\dagger H)(\eta \eta^\dagger) + \lambda_{\eta\phi}(\eta \eta^\dagger)(\phi \phi^\dagger)
+V_{\rm{soft}},\label{eq:scalarpot}
\end{eqnarray}
where $V_{\rm{soft}}$ contains terms that break the $SU(2)_N$ global symmetry softly. We shall assume these soft breaking terms to be of dimension-two with its form given by
\begin{equation}
V_{\rm{soft}}=m_1^2\left| \phi_2 \right|^2+\left( m_2^2 \phi_1^2+m_3^2\phi_2^2+\rm{h.c} \right)+m_4^2 \left|\eta_2\right|^2. \label{eq:soft}
\end{equation}
Here, $\phi_{1,2}$ ($\eta_{1,2}$) denote the first and second components of the field $\phi$ ($\eta$). 
The structure of $V_{\rm{soft}}$ in~\autoref{eq:soft} can be justified as arising from the interactions of a spurion field $\chi$ associated with the spontaneous breaking of $SU(2)_N$ symmetry. Assuming a $\chi \to -\chi$  reflection symmetry, the interactions between $\chi$ and the ($\phi,\, \eta)$ fields are contained in the  potential given by
\begin{align}
V_{\rm{spurion}}=&\kappa_1\left| \phi \chi^\dagger \right|^2+\left\{ \kappa_2 \left( \phi i \tau_2 \chi^T \right)^2+\kappa_3 \left( \phi^* \chi^T \right)^2+\rm{h.c}  \right\}+\kappa_4\left| \eta \chi^\dagger \right|^2.\label{eq:Vspurion}
\end{align}
When the spurion field $\chi$ acquires a VEV aligned in the direction $\langle \chi \rangle = (0~w)$, these interactions will lead to the effective soft-breaking terms of~\autoref{eq:soft}, with $m_i^2=\kappa_i w^2$. Although $SU(2)_N$ symmetry has been broken softly in the potential of~\autoref{eq:soft}, these terms are compatible with the choice of the vacuum structure of $\phi$ as given in~\autoref{eq:VEV-u}. The soft terms of~\autoref{eq:soft} would generate masses for the three would-be Goldstone bosons $J_\alpha$ from the $\phi$ field. Defining ${\rm Re}(\phi_1)/\sqrt{2} = J_1$, ${\rm Im}(\phi_1)/\sqrt{2} = J_2$ and ${\rm Im}(\phi_2)/\sqrt{2} = J_3$, their masses arising from $V_{\rm soft}$ of~\autoref{eq:soft}) are found to be
\begin{equation}
    M^2_{J_1} = -4{\rm Re}(m_3^2),~~~M^2_{J_2} = -m_1^2+2 {\rm Re}(m_2^2-m_3^2),~~~M_{J_3}^2 = -m_1^2-2{\rm Re}(m_2^2+m_3^2)~.
    \label{eq:Maj_mass}
\end{equation}
We shall take the soft breaking terms $m_i^2$ to be $\geq {\cal O} (100~{\rm MeV})^2$, so that the $J_\alpha$ fields  would have masses of order 100 MeV or larger, posing no cosmological and astrophysical problems associated with $N_{\rm eff}$ and stellar evolution. We also note that the soft breaking terms of~\autoref{eq:soft} are not allowed in the case of gauged $SU(2)_N$ symmetry. Here of course, the would-be Goldstone bosons $J_\alpha$ are absorbed by the gauge fields. In~{\autoref{sec:Q4}} we also discuss a realization of the basic idea for a large neutrino magnetic moment with a non-Abelian $Q_4$ subgroup of $SU(2)_N$, in which case there is no need for the soft breaking since there are no would-be Goldstone bosons associated with discrete symmetries.

The cross-couplings of the $\eta$ and $\phi$ fields with the SM Higgs doublet $H$, viz., the $\lambda_{H\eta}$ and $\lambda_{H \phi}$ terms of~\autoref{eq:scalarpot}, would contribute to the masses of $\eta$ and $\phi$, which we can absorb into their bare masses.  The $\lambda_{H\phi}$ coupling would also lead to invisible decay of the SM Higgs boson. We can easily accommodate the current limits on this decay by choosing $\lambda_{H\phi}$ to be sufficiently small.

\begin{figure}[!tb]
    \centering
\includegraphics[width=0.7\textwidth]{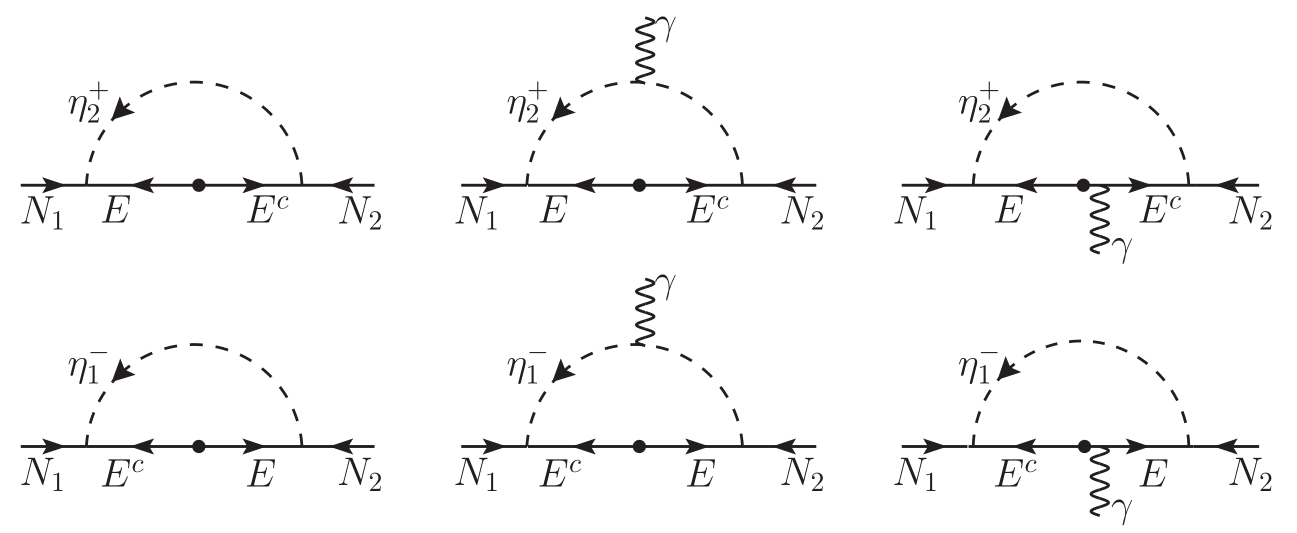}
    \caption{Feynman diagrams generating  the mass term $m_N$ (first column) and magnetic moments $\mu_N$ (the last two columns) for the $N_i$ fields. }
    \label{fig:nmass}
\end{figure}

In the $SU(2)_N$ symmetric limit, the charged scalars $\eta_1^+$ and $\eta_2^+$ are degenerate in mass. The quartic couplings $\lambda$ and $\lambda^\prime$, along with the soft-breaking terms in~\autoref{eq:scalarpot} break the $SU(2)_N$ symmetry, lifting the mass degeneracy and inducing mixing between $\eta_1^+$ and $\eta_2^+$. In the ($\eta^+_1, \eta^+_2$) basis, the corresponding mass matrix is given by
\begin{equation}
M^2_{\eta_1\eta_2}=\begin{pmatrix}
\hat{m}^2_\eta & \qquad \lambda^\prime u^2  \\
\lambda^\prime u^2 & \qquad \hat{m}^2_\eta+\lambda u^2+m_4^2
\end{pmatrix}.
\label{eq:M-eta}
\end{equation}
Here we have defined $\hat{m}^2_\eta = m_\eta^2 + \lambda_{H\eta} v^2$. 
The mass eigenstates are given by
\begin{align}
\eta_A^+=c_\theta\, \eta_1^+-s_\theta\, \eta_2^+, \quad \quad
\eta_B^+=s_\theta\, \eta_1^++c_ \theta\, \eta_2^+,
\end{align}
where $c_x\equiv \cos(x)$ and $s_x\equiv \sin(x)$. The mixing angle $\theta$ is given by
\begin{equation}
\tan (2\theta)=-\frac{2\lambda^\prime u^2}{\lambda u^2+m_4^2}.
\end{equation}
 In the limit where the $SU(2)_N$-breaking terms are much smaller than $m^2_\eta$, i.e., when $m^2_\eta \gg (\lambda, \lambda') u^2, m_4^2$, the mass difference between the charged scalars is found to be
 \begin{equation}
\frac{M_{\eta_B}^2 - M_{\eta_A}^2}{M_{\eta_B}^2} \simeq \frac{u^2}{M_{\eta_B}^2} \sqrt{4 \lambda'^2 + \left(\lambda + \frac{m_4^2}{u^2}\right)^2}~.
\label{eq:supp}
\end{equation}
The proposed mechanism to enhance the neutrino magnetic moment relative to neutrino mass requires the $SU(2)_N$ breaking effects to be minimized. If we choose $\lambda \sim \lambda' \sim 10^{-3}$, $m_4 \ll u \sim {\cal O}(5~{\rm GeV})$ and 
$M_{\eta_{A}} \simeq M_{\eta_B} \sim 500$ GeV, this suppression factor obtained from~\autoref{eq:supp} is of order $10^{-7}$, which is sufficient to realize $\mu_\nu \sim 10^{-11} \mu_B$, as we shall show. With the choice of $u \sim 5$ GeV, the $N$ fields would acquire masses of order 5 GeV, in which case there are no stringent constraints arising from meson decays.
\begin{figure}[!tb]
    \centering
\includegraphics[width=0.7\textwidth]{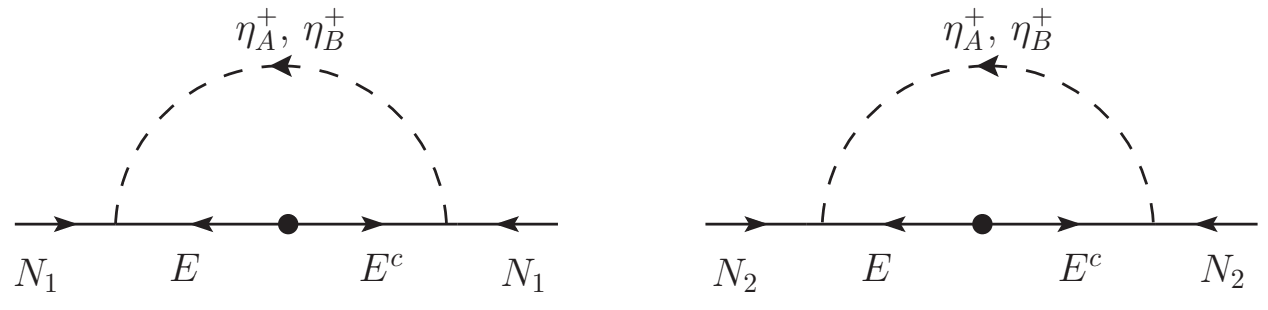}
    \caption{The Feynman diagram contributing to the diagonal entries of the mass matrix $m_N$, induced by the mixing between $\eta_1^+$ and $\eta_2^+$ }
    \label{fig:feyn_diag}
\end{figure}
Owing to the spontaneous and soft breaking  of $SU(2)_N$ symmetry, the singlet fermions $N_i$ will acquire {\it Majorana} masses through quantum corrections. 
The leading one-loop Feynman diagrams generating the 
off-diagonal entry $m_{N_{12}}$
are shown in the first column of~\autoref{fig:nmass}.
Diagonal entries $m_{N_{11}}$ and $m_{N_{22}}$ would arise from the diagrams of~\autoref{fig:feyn_diag}.  The last two columns of~\autoref{fig:nmass} also show the Feynman diagrams that generate off-diagonal magnetic moments for $N_i$ (the diagonal magnetic moments arising from the diagram of~\autoref{fig:nmass} is identically zero owing to the Majorana nature of $N$). The off-diagonal entry $m_{N_{12}}$ is evaluated to be
\begin{align}
m_{N_{12}}=\frac {(c_\theta^2-s_\theta^2)ff^\prime M_E}{16 \pi^2}\left(\frac{ \left( M_{\eta_B}^2-M_{\eta_A}^2  \right) M_E^2}{(M^2_E-M^2_{\eta_A})(M^2_E-M^2_{\eta_B})}\log\left[ \frac{M_{\eta_B}^2}{M_E^2} \right]  -\frac {m^2_{\eta_A}}{M^2_E-m^2_{\eta_A}}\log\left[ \frac{M_{\eta_A}^2}{M_{\eta_B}^2} \right]\right). \label{eq:neut_m_2}
\end{align}
It is worthwhile noting that individual diagram in~\autoref{fig:nmass} is logarithmically divergent, but the sum of two diagrams is finite. Note that this mass term would vanish in the $SU(2)_N$-symmetric limit where $M_{\eta_A} = M_{\eta_B}$. The diagonal mass terms arising from~\autoref{fig:feyn_diag} has the feature that $m_{N_{11}}=-m_{N_{22}}$ with the contribution evaluated to be
\begin{equation}
m_{N_{22}}=\frac {s_\theta\,ff^\prime M_E}{16 \pi^2}\left(\frac{ \left( M_{\eta_B}^2-M_{\eta_A}^2  \right) M_E^2}{(M^2_E-M^2_{\eta_A})(M^2_E-M^2_{\eta_B})}\log\left[ \frac{M_{\eta_B}^2}{M_E^2} \right]  -\frac {m^2_{\eta_A}}{M^2_E-m^2_{\eta_A}}\log\left[ \frac{M_{\eta_A}^2}{M_{\eta_B}^2} \right]\right).
\end{equation}
This term also vanishes in the $SU(2)_N$-symmetric limit when $M_{\eta_A} = M_{\eta_B}$. 

As for the magnetic moments for the $N_i$ fields which arise from the diagrams in the last two columns of~\autoref{fig:nmass}, note that the charges circulate in opposite directions in the loop diagrams shown in the first and second columns. Consequently, the contributions from these diagrams add constructively to the transition magnetic moment $\mu_{N_{12}}$, which is given by (see for e.g., Ref.~\cite{Cheung:2001ip,Cheung:2001sb})
\begin{align}
\mu_{N_{12}}=&\frac {e}{32\pi^2}\left\{ \frac{M_E }{M_{\eta_B}^2}\rm{Re}(ff^\prime)\left(  Q_{\eta_B^+} F_3 (x)-Q_E F_6(x)\right) +\frac{M_E}{M_{\eta_A}^2}\rm{Re}(-ff^\prime)\left(  Q_{\eta_A^-} F_3 (x)-Q_{E^c} F_6(x)\right) \right\}, \nonumber \\
\simeq &\frac {m_e}{8\pi^2}\left\{ \frac{M_E}{M_{\eta_B^2}}\rm{Re}(ff^\prime)\left(  Q_{\eta_B^+} F_3 (x)-Q_E F_6(x)\right) \right \} \mu_B,
\label{eq:mu_N12}
\end{align} where $x=M_E^2/M_{\eta_A}^2$,  and we have neglected terms proportional to $m^2_N/m^2_{\eta_{A/B}}$. The functions $F_3$ and $F_6$ are given by 
\begin{align}
F_3(x)&=\frac {1}{(1-x)^3}\left( 1-x^2+2x\ln x \right),\\
F_6(x)&=\frac {1}{(1-x)^3}\left( -3+4x-x^2+2\ln x \right).
\end{align}
In the second line of ~\autoref{eq:mu_N12} we have used the approximation $M_{\eta_A}\simeq M_{\eta_B}$, whence the two terms of the first line become equal. Note that there is no $SU(2)_N$-breaking suppression in the magnetic moments, which is the reason for it to be large, in relation to the mass term which is suppressed by $SU(2)_N$ breaking effects.

\subsection{Experimental constraints}
\label{sec:constraints}

Here we analyze the experimental constraints on the model parameters, which will be used in estimating the maximally allowed neutrino magnetic moment in~\autoref{sec:estimates}.

The model has an electrically charged vector-like lepton $E$, which is an $SU(2)_L $ singlet, as well a pair of charged scalars $(\eta_A^+, \eta_B^+)$, which are also $SU(2)_L$ singlets. 
The mass of $E$ is constrained by the ATLAS experiment~\cite{ATLAS:2024mrr}, which sets lower limits of $320~\mathrm{GeV}$ if it is electron-like and $400~\mathrm{GeV}$ if it is muon-like.  Electron-like (muon-like) vector-like leptons decay primarily into final states with electrons (muons).  The search is based on the pair production of vector-like leptons which decay into multi-lepton (two, three and four) final states. If $E$ belongs to an $SU(2)_L$ doublet, a scenario we shall discuss in~\autoref{sec:su2_L_doublet}, the corresponding lower mass limits are more stringent: $1220 ~\mathrm{GeV}$ for electron-like and $1270~\mathrm{GeV}$ for muon-like~\cite{ATLAS:2024mrr}. The constraints on tau-like vector-like  leptons are weaker. The CMS collaboration~\cite{CMS:2022nty} has set lower limits of  $150~\mathrm{GeV}$ and $1045~\mathrm{GeV}$ for $SU(2)_L$-singlet and doublet tau-like  vector-like leptons. In all cases, decays of vector-like leptons arise through $E-\ell$ mixing where $\ell= e,\,\mu$, or $\tau$. Such mixings are present in our framework, arising from $\tilde{m}_e$ and ${\cal Y}_e$ terms of the Lagrangian; see~\autoref{eq:Yuk_N_E_eta_singlet}. With such mixings present, $E$ can decay into $e+Z$, $e+h$ and $\nu+W^-$, which were the final states in the experimental searches.

As for the charged scalars $(\eta_A^+, \eta_B^+)$, 
when $M_E \leq  M_{\eta_{A/B}}$,  $\eta_{A/B}$ would decay predominantly into $\bar{E}$ and a neutrino. The vector-like lepton $E$ would then decay into a charged lepton and a Higgs/$Z$ boson or a neutrino plus $W$. If $M_E \geq  M_{\eta_{A/B}}$, the charged scalar decays into charged leptons and a neutrino. The collider constraints depend on the branching fractions to each lepton flavor. Using the LHC and LEP constraints, it has been shown $\eta_{A/B}^+>65~\mathrm{GeV}$ are still allowed~\cite{Cao:2017ffm}. For decays exclusively to electrons, $\mathcal{B}_e=100\%$, the LHC searches exclude scalar masses in the interval $(107\text{–}425)\,\mathrm{GeV}$~\cite{Babu:2019mfe,Das:2025oww,ATLAS:2019lff, ATLAS:2014zve}. For decays exclusively to muons, the singlet charged scalar in the mass range $(425\text{–}450)~\mathrm{GeV}$ are excluded~\cite{Das:2025oww,ATLAS:2019lff, ATLAS:2014zve}; for decays exclusively to taus with $\mathcal{B}_\tau=100\%$, the mass range $(100\text{–}350)~\mathrm{GeV}$ has been excluded~\cite{Das:2025oww,ATLAS:2024fub}. Since the $E-\ell$ mixing parameters are free within the model,  we impose  a relatively weak lower bound, $M_{\eta_{A/B}} \geq 100\,\mathrm{GeV}$, in our parameter scan. However, for the benchmark points that we present, we adopt the more stringent bound $M_{\eta_{A/B}}\geq450\,\mathrm{GeV}$.

\begin{figure}[!tb]
    \centering
\includegraphics[width=0.7\textwidth]{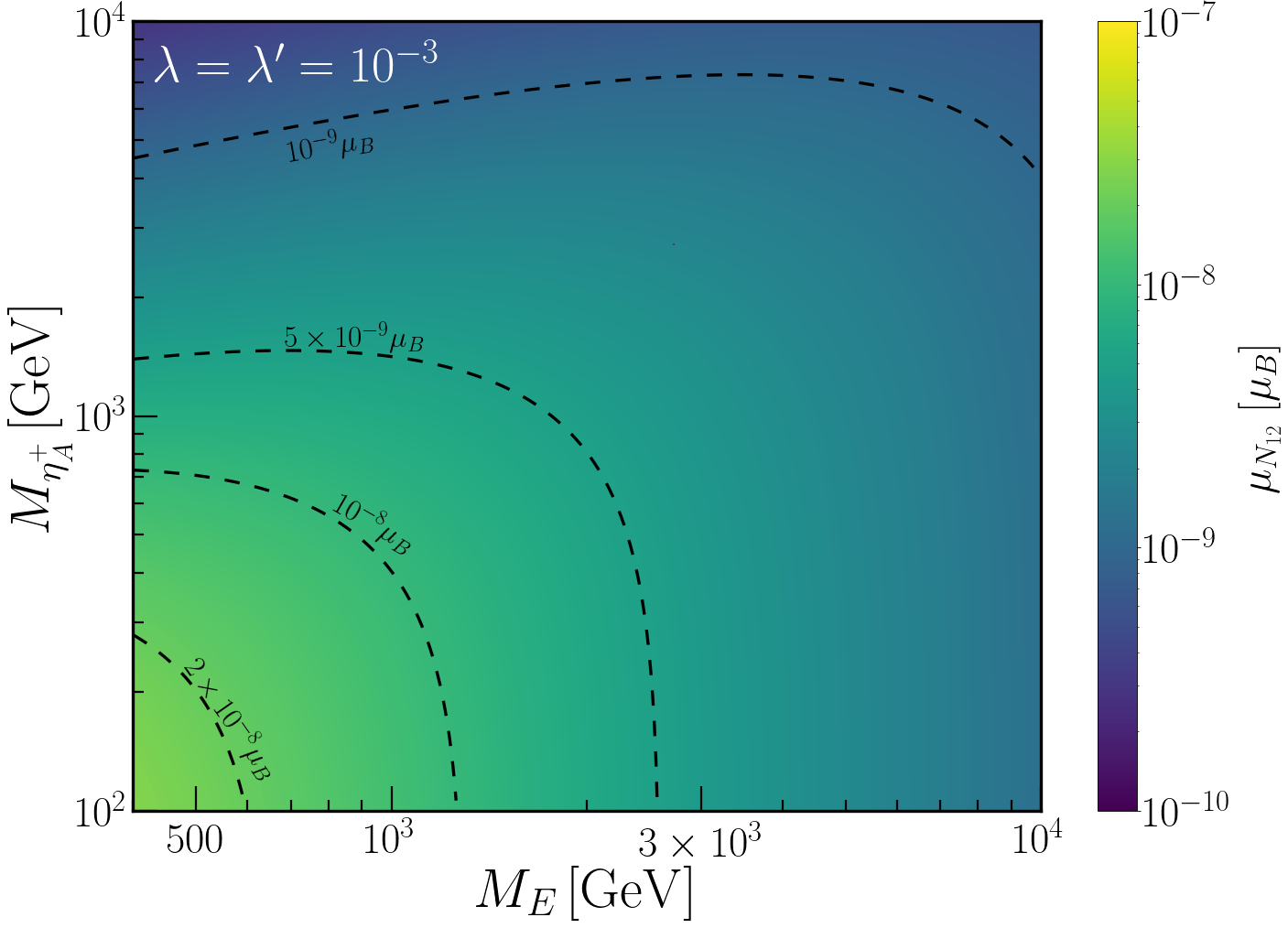}
    \caption{The mass of vector-like lepton $M_E$ versus the mass of charged scalar $M_{\eta_A^+}$ color coded by neutrino magnetic moment $\mu_{N_{12}}$. We have fixed $\lambda=10^{-3}$ and and $f=f^\prime =1$. }
    \label{fig:mE_meta_mNu}
\end{figure}

To estimate the transition magnetic moments among active neutrinos allowed in our framework, we first evaluate the transition magnetic moment $\mu_{N_{12}}$ for the sterile neutrinos. This estimate only depends on the constraints listed above. In~\autoref{fig:mE_meta_mNu}, we present transition magnetic moment $\mu_{N_{12}}$ in the $M_E-M_{\eta_A^+}$  plane, fixing $\lambda=\lambda^\prime=10^{-3}$ and $f,f^\prime = 1$. The mass of $N$ does not play a significant role here, since it is assumed by much smaller than the $(\eta,E$) masses.
We find that $\mu_{N_{12}}$ can reach values as large as $\mathcal{O}(10^{-8}\,\mu_B)$, consistent with experimental constraints. As expected,  $\mu_{N_{12}}$ decreases as the masses $M_E$ and $M_{\eta_A^+}$ increase. The  transition magnetic moments among active neutrinos, $\mu_\nu$, are obtained through $\nu-N$ mixing parametrized by the matrix $\rho$, see~\autoref{eq:mag_SM_neut}. Since the matrix $\rho$ also determines the light neutrino mass matrix through~\autoref{eq:mass_SM_neut}, there are additional constraints the model should satisfy. We shall see that in this framework, too large magnetic moments would lead to too small neutrino masses.

The heavy neutral leptons of the model form a pair of pseudo-Dirac fermions composed of $(N + \rho \nu)$ and $\nu^c$. Since the mixing parameter $\rho$ will be assumed to be sizable, these heavy neutral leptons (HNL) can be produced through $W$ and $Z$ boson exchange. There are experimental limits on such heavy neutral leptons from direct collider searches. In our framework, the HNL would decay invisibly into an active neutrino and a scalar $J_\alpha$, the would-be Goldstone boson associated with $SU(2)_N$ global symmetry breaking: $\nu^c \to \nu + J_\alpha$. These decays will be more dominant compared to 3-body decays mediated by $W$ and $Z$ bosons.  Such invisible decays are not constrained by collider searches, thus evading the stringent constraints on heavy sterile neutrinos that arise from their visible decays~\cite{Bolton:2019pcu}. 
The masses of the $J_\alpha$ fields are proportional to the soft $SU(2)_N$ breaking terms and are given in~\autoref{eq:Maj_mass}. We choose $m^2_{1,2,3} \geq {\cal O}(100~{\rm MeV})^2$, which would ensure that they are  safe from $N_{\rm eff}$ constraints~\cite{Planck:2018vyg, ACT:2020gnv, SPT-3G:2021wgf}.  Consequently, the dominant constraints on the HNL parameters of the model arise from their mixing with the active neutrinos. 

We shall assume that the HNL mass is in the range $(5-10)$ GeV. Meson decays do not pose significant constraints in this mass range of HNL. Since its mass arises from Yukawa coupling and is of order $(y u, y'u)$ (see~\autoref{eq:MRprime}), for the $SU(2)_N$-breaking VEV $u$ of order $(5-10)$ GeV, a range desired to maximize the neutrino magnetic moments, the HNL mass cannot be much above this range. For HNL in this mass range,  the primary constraints on the active–sterile mixing arise from short-baseline experiments such as NuTeV~\cite{NuTeV:2002daf,CCFRNuTeV:1998gjj,Naples:1998va,Avvakumov:2002jj}, ICARUS~\cite{Antonello:2012pq}, NOMAD~\cite{Vannucci:2014wna,Astier:2001yj,Astier:2003gs} and CHARM-II~\cite{charm2}, as well as from lepton-flavor-conservation (LFC) constraints~\cite{Fernandez-Martinez:2016lgt} and hadron-lepton universality~\cite{PhysRevD.97.072012, PhysRevLett.115.071801,Bryman:2019bjg}. The product of active–sterile mixing parameters, $\left|\rho_{\ell i}\rho_{\ell^\prime i}\right|$, is constrained by short-baseline neutrino oscillation experiments. For the HNL in the mass range $(5-10)~\rm{GeV}$, the most stringent constraints arise from the NOMAD experiment~\cite{Astier:2001yj}, which sets $\left|\rho_{\mu i}\rho_{\tau i}\right| < 1.63 \times 10^{-4}$ from $\nu_\mu \to \nu_\tau$ oscillation searches, and NuTeV~\cite{NuTeV:2002daf}, which constrains $\left|\rho_{\mu i}\rho_{e i}\right| < 5.5 \times 10^{-4}$ from $\nu_\mu \to \nu_e$ oscillation searches. In comparison, the constraint on $\left|\rho_{e i}\rho_{\tau i}\right|$ from $\nu_e \to \nu_\tau$ oscillation searches is considerably weaker,  with NuTeV~\cite{CCFRNuTeV:1998gjj} setting an upper limit of $\left|\rho_{e i}\rho_{\tau i}\right| \leq 0.1$.

Another significant constraint arises from lepton flavor universality, which is tested through the ratios of decay rates of charged leptons, pseudoscalar mesons, and the W boson. For the sterile neutrino in the mass range $(5-10)~\rm{GeV}$, these constraints are approximately given by $\left| \rho_{ei} \right|^2<6 \times 10^{-3}$, $\left| \rho_{\mu i} \right|^2<2 \times 10^{-3}$ and $\left| \rho_{\tau i} \right|^2<8 \times 10^{-3}$~\cite{deGouvea:2015euy}. An important constraint arises from lepton-hadron universality, since the Fermi constant $G_F$ used to extract $V_{ud}$ from nuclear beta decay will be shifted from the value $G_\mu$ obtained from the muon decay in presence of $\nu_\mu-N$ mixing, with the true $G_F$ being larger than $G_\mu$ extracted from muon decay~\cite{Bryman:2019bjg,Crivellin:2021njn}. Consequently, the $\left| V_{ud} \right|^2$ extracted from nuclear beta decay must be smaller than the current experimental value, making the Cabibbo anomaly~\cite{Kirk:2020wdk} worse. Requiring the Cabibbo anomaly to shift by only $1\sigma$, we can obtain the approximate limit $\left| \rho_{\mu i} \right|, \, \left| \rho_{e i} \right| \leq 0.03$. We shall use these limits in our estimates of the neutrino transition magnetic moments in the next section.

\begin{figure}[!tb]
    \centering
\includegraphics[width=0.45\textwidth]{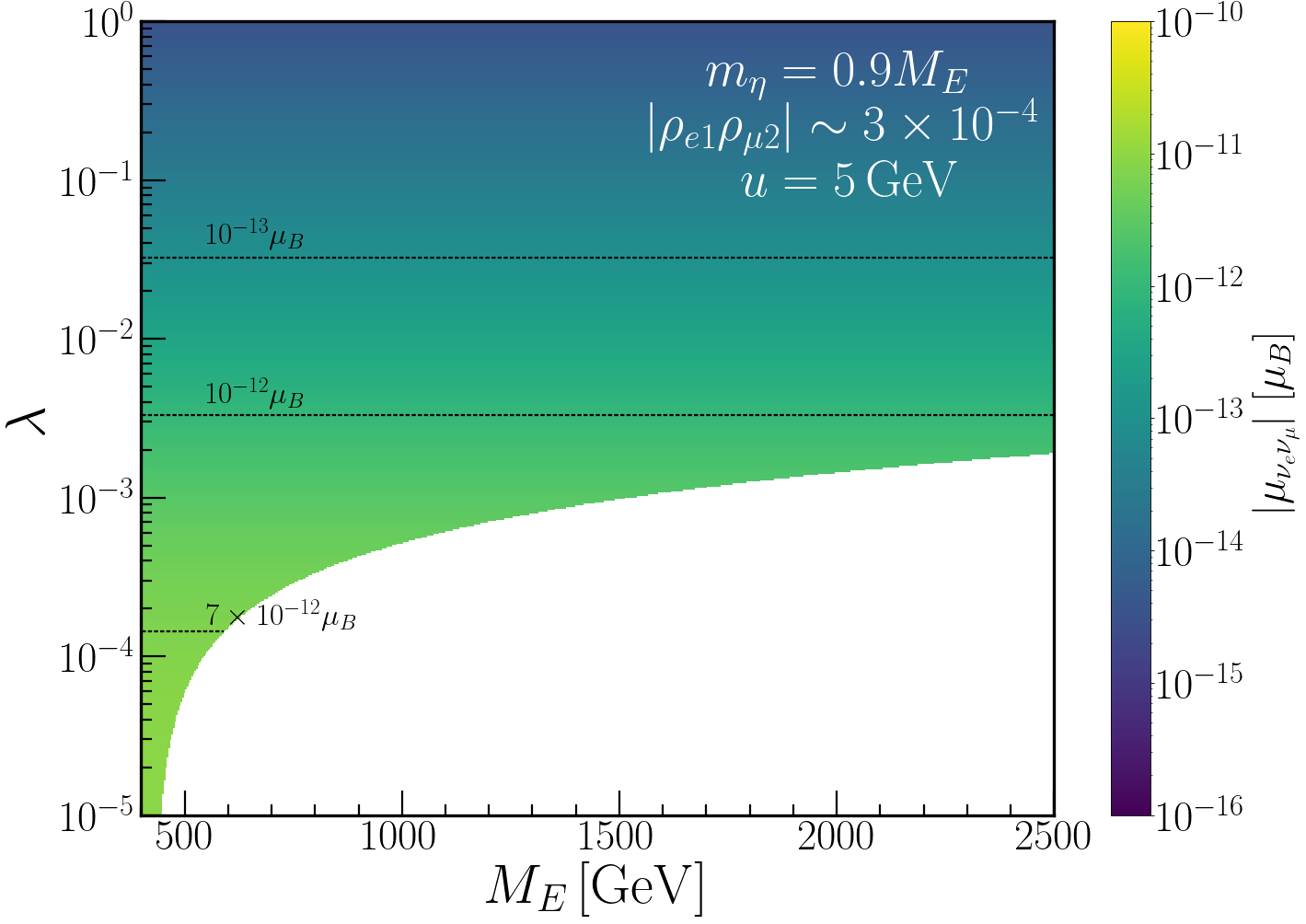}
\includegraphics[width=0.45\textwidth]{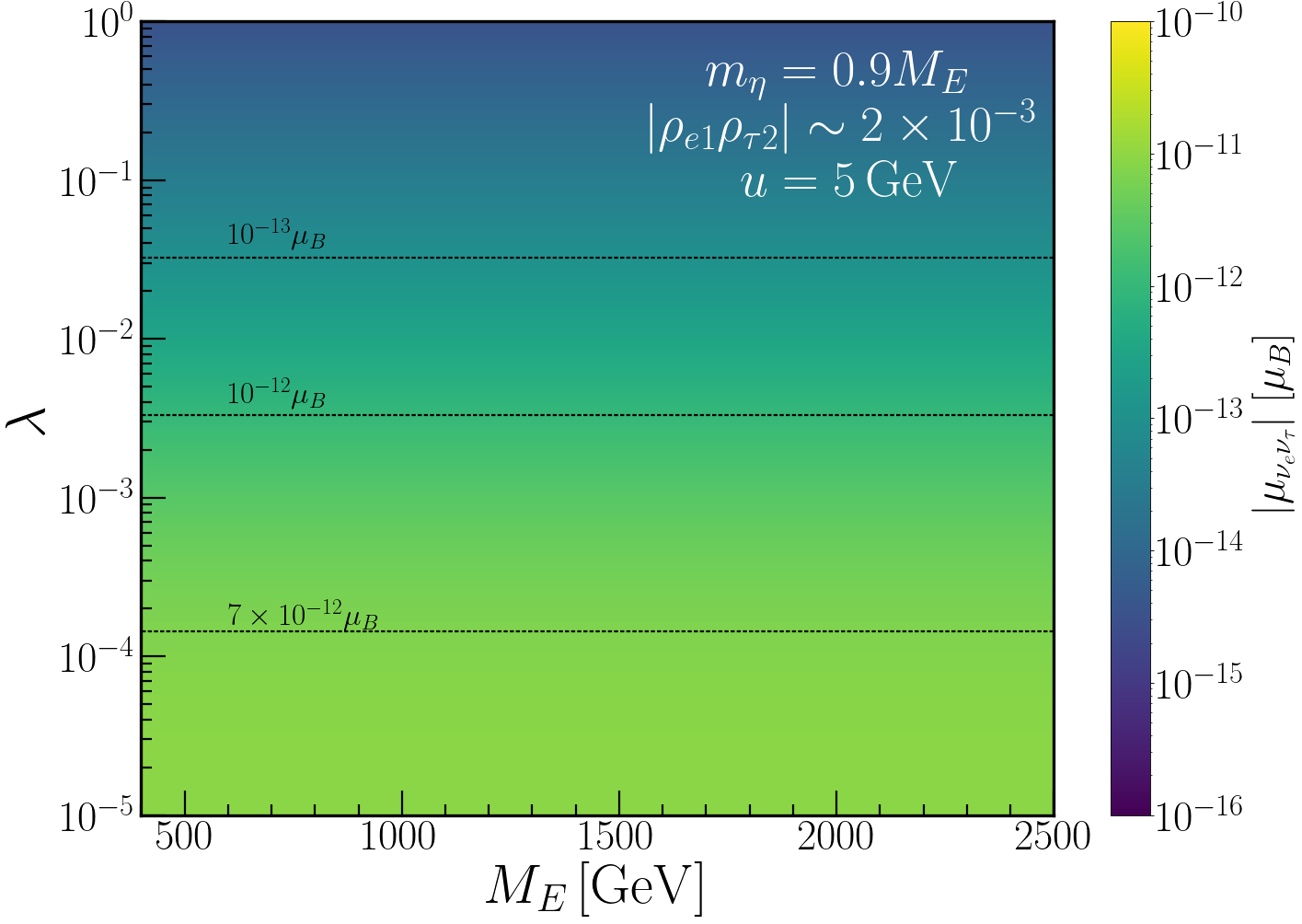}
    \caption{ The mass of the $SU(2)_L$ singlet vector-like lepton $M_E$ versus quartic coupling $\lambda$, colour-coded by the active neutrino transition magnetic moment  $\mu_{\nu_e \nu_\mu}$ (left panel) and $\mu_{\nu_e \nu_\tau}$ (right panel). The color-coded points satisfy the correct order of magnitude of the Standard Model neutrino mass, $m_\nu\sim 5 \times 10^{-11}\,\rm{GeV}$. The white region corresponds to parameter points for which the generated neutrino mass is smaller than the observed value.  We fix $u=5~\mathrm{GeV}$, $\lambda=\lambda^\prime$ and the sterile-active mixing to $\left| \rho_{e1}\rho_{\mu 2} \right|\sim 3\times10^{-4}$ (left panel) and $\left| \rho_{e1}\rho_{\tau 2} \right|\sim 2\times10^{-3}$ (right panel), while varying Yukawa couplings $f$ and $f^\prime$.  }
    \label{fig:singlet_mE_L}
\end{figure}

\subsection{Magnetic moment estimates}
\label{sec:estimates}

To demonstrate the range of magnetic moments of active neutrinos that can be realized while also reproducing the observed neutrino masses and mixings, we present the $m_E$–$\lambda$ parameter space in~\autoref{fig:singlet_mE_L}, color-coded by $\mu_{\nu_e\nu_\mu}$ (left panel) and $\mu_{\nu_e\nu_\tau}$ (right panel), for parameter points that reproduce the correct order of magnitude of the active neutrino mass, viz., $m_\nu \sim 5 \times 10^{-11}\,\mathrm{GeV}$. For illustration, we choose $\left| \rho_{e1}\rho_{\mu 2} \right|\sim 3\times10^{-4}$ and $\left| \rho_{e1}\rho_{\tau 2} \right|\sim 2\times10^{-3}$, both of which lie below the experimental constraints on active-sterile neutrino mixing. The plots are obtained by fixing  $u=5\,\mathrm{GeV}$, $\lambda=\lambda^\prime$, and soft-breaking parameter $m_{4}^2 = (100\,\rm{MeV})^2$. For each parameter point, we varied the Yukawa couplings $f$ and $f^\prime$ to obtain the correct $m_\nu$ scale. As $M_E$ increases, $m_N$ decreases, requiring larger values of the Yukawa couplings $f$ and $f^\prime$ to reproduce the observed neutrino mass scale. Once these couplings exceed the perturbative unitarity limit, the correct neutrino mass scale can no longer be accommodated, and the corresponding parameter space is shown in white. We take $|ff^\prime|<2$ as a conservative approximate perturbative unitarity bound. 

The active neutrino transition magnetic moments can reach values as large as $\mathcal{O}(10^{-11} \,\mu_B)$ for both $\mu_{\nu_e\nu_\mu}$ and $\mu_{\nu_e\nu_\tau}$. Since the allowed value of  $\left| \rho_{e1}\rho_{\mu 2} \right|$ is smaller than $\left| \rho_{e1}\rho_{\tau 2} \right|$, there is significant parameter space for which the correct neutrino mass scale cannot be achieved, as indicated by the white region. For fixed $m_4^2$, varying $\lambda$ determines the mass splitting between the charged scalars $\eta_A^+$ and $\eta_B^+$, while $m_4^2$ sets the minimum mass splitting that can be achieved. This mass splitting in turn determines the transition magnetic moment of the  active neutrinos. As a result, the neutrino magnetic moment exhibits only a mild dependence on $\lambda$ once $\lambda \lesssim m_4^2/u^2$. It is important to emphasize that $m_4^2$ does not contribute to the masses of the would-be Goldstone bosons $J_\alpha$ and is therefore not constrained by $\Delta N_{\rm eff}$ measurements. Consequently, smaller values of $m_4^2$ are also allowed, which could lead to larger neutrino magnetic moments.\footnote{A fine-tuned scenario with $\lambda+m_4^2 \approx 0$ could lead to larger values of neutrino magnetic moments, regardless of the individual signs and magnitudes of $\lambda$ and $m_4^2 $. We do not explore this possibility here.}

\begin{table}
\centering
\begin{tabular}{ c p{2.2cm}  p{2.0cm} p{2.0cm} p{2.0cm} p{2.0cm} p{2.0cm}   }
\toprule[1pt]
\toprule[1pt]
& BP1  &BP2 & BP3& BP4 & BP5 \\
\cmidrule[0.5pt]{2-6}
$M_E\,[\mathrm{GeV}]$& $600$& $450$& $600$& $450$ & $400$\\

$\hat{m}_{\eta}\,[\mathrm{GeV}]$& $590$& $470$& $590$& $470$& $450$\\

$\lambda$&  $3\times 10^{-4}$& $3\times 10^{-4}$&  $3\times 10^{-4}$& $4\times 10^{-4}$& $ 3 \times 10^{-4}$ \\

$\lambda^\prime$&  $ 10^{-4}$& $10^{-4}$&  $ 10^{-4}$& $10^{-4}$& $10^{-4}$  \\
$m_4^2\,[\mathrm{GeV}^2]$&  $ 10^{-2}$& $10^{-4}$&  $ 10^{-2}$& $10^{-4}$& $0$  \\
$f, \,\, f^\prime$&  $\sqrt{2}$& $\sqrt{2}$ &$\sqrt{2}$& $\sqrt{2}$& $\sqrt{2}$\\
$u\,[\mathrm{GeV}]$&  $5$& $5$ &$5$& $5$& $5$\\
\hline
$\sin^2\theta_{12}$& $0.2829$& $0.2933$ & $0.3091$& $0.3080$ & $0.3070$ \\
$\sin^2\theta_{13}$& $0.0219$&  $0.0219$ & $0.0222$& $0.0222$& $0.0219$ \\
$\sin^2\theta_{23}$& $0.5610$& $0.5619$& $0.5973$& $0.5619$& $0.5611$ \\
$\delta_{\mathrm{CP}}$&  $177.0^\circ$& $176.9^\circ$& $297.2^\circ$ & $285.0^\circ$&  $177.7^\circ$\\
$\Delta m_{21}^2/10^{-5}\mathrm{eV}$&  $7.7927$& $7.662$& $ 7.484$& $7.491$& $7.492$ \\   
$\Delta m_{31}^2/10^{-3}\mathrm{eV}$ [NO]& $2.5487$& $2.5401$&  - &  -& $2.5337$ \\
$\Delta m_{23}^2/10^{-3}\mathrm{eV}$ [IO]&  -& -& $2.537$& $2.510$ & -\\
\hline
$\left| \mu_{e\mu}/\mu_B \right|$& $2.32 \times 10^{-12}$& $5.37 \times 10^{-12}$& $7.17 \times 10^{-12}$& $1.70 \times 10^{-11}$&  $5.77 \times 10^{-12}$ \\
$\left| \mu_{e\tau}/\mu_B \right|$& $1.24 \times 10^{-12}$& $2.91 \times 10^{-12}$& $8.74 \times 10^{-12}$& $1.93\times 10^{-11}$&  $3.19 \times 10^{-12}$\\
$\left| \mu_{\mu \tau}/\mu_B \right|$& $4.04\times 10^{-12}$& $9.14\times 10^{-12}$& $1.70 \times 10^{-12}$& $3.88 \times 10^{-12}$& $9.57 \times 10^{-12}$\\
\hline
$\chi^2$& $1.83$& $0.577$& $2.08$& $2.59 \times 10^{-5}$& $4.67\times 10^{-4}$\\
\bottomrule[1pt]
\bottomrule[1pt]
\end{tabular}
\caption{The benchmark point fits for the neutrino oscillation data and associated neutrino magnetic moment for the $SU(2)_L$ singlet scenario, with a softly broken $SU(2)_N$ global symmetry. Here NO and IO refer to the normal and inverted orderings of neutrino masses.}
\label{tab:benchmark_points_su2}
\end{table}

In~\autoref{tab:benchmark_points_su2}, we present the benchmark fits to the neutrino oscillation data, along with the corresponding neutrino magnetic moments for both the normal and inverted hierarchies.{\footnote{To fit the neutrino oscillation data, we perform a $\chi^2$ minimization, where the $\chi^2$ function is defined as
\begin{equation}
\chi^2=\sum_{\mathrm{all, observables}} \left( \frac{\mathrm{theoretical, prediction}-\mathrm{experimental, central, value}}{\mathrm{experimental,}1\sigma\mathrm{,error}} \right)^2.
\end{equation}}} The $\nu-N$ mixing matrix $\rho$ for the benchmark points are provided in~\autoref{sec:rhomat}. Since the total neutrino mass is larger in the inverted hierarchy, for a given choice of $M_{\eta_{A/B}^+}$ and $M_E$, the inverted hierarchy allows for larger transition magnetic moments of active neutrinos compared to the normal hierarchy. In the normal hierarchy, since $\nu_3$ is the heaviest mass eigenstate and is predominantly composed of $\nu_\mu$ and $\nu_\tau$, the transition magnetic moment $\mu_{\nu_\mu\nu_\tau}$ is the largest. In the inverted hierarchy, $\nu_1$ and $\nu_2$ are the two heaviest mass eigenstates, so $\mu_{\nu_e\nu_\tau}$ and $\mu_{\nu_e\nu_\mu}$ are the largest and are of similar order. As discussed above, the $N_{\rm{eff}}$ measurements doesnt constrain $m_4^2$ and lower values of $m_4^2$ are allowed, which can enhance the magnetic moment. This is demonstrated for BP2 and BP4, where the neutrino magnetic moment of active neutrinos is $\mathcal{O}(10^{-11}\,\mu_B)$. We have included BP5 which has $m_4^2=0$, which is a realization of the model with gauged $SU(2)_N$. This scenario is discussed in~\autoref{sec:gauged}. 

It is worth noting that the BSM fields $ \phi$, $\eta$, $E$  could also be charged under the color group $SU(3)_c$. Since the same color factor is multiplied to both  $m_N$ and $\mu_N$, it can be used to further enhance the neutrino magnetic moment when the neutrino mass in the color-singlet scenario lies below the observed scale. The experimental constraints on colored particles from collider searches are however, much more stringent. We have not pursued this option.

\subsection{Model with \boldmath{$SU(2)_L$} doublet fields}
\label{sec:su2_L_doublet}
In this section, we briefly outline the scenario in which  $\eta$, $E$ and $E^c$ transform as doublets under the $SU(2)_L$ gauge symmetry. The particle content is analogous to the $SU(2)_L$ singlet scenario, and their charges under $SU(2)_L  \times U(1)_Y \times (SU(2)_N)$ are given by
\begin{equation}
\eta \equiv \left( \begin{matrix}
\eta_1^+ & \eta_2^+ \\
\eta_1^0 & \eta_2^0
\end{matrix} \right) \equiv (2,1)({\bf 2}), \quad E\equiv\begin{pmatrix}
E^+ &E^0 
\end{pmatrix}\equiv (2,-1)({\bf 1}),
\end{equation}
while $N, \nu^c, \psi$ fields carry the same quantum numbers as in~\autoref {eq:QN_singlet}.  As in the $SU(2)_L$-singlet scenario, we assume that the $SU(2)_N$ soft-breaking terms can be written in a form similar to that in~\autoref{eq:soft}. The relevant Yukawa Lagrangian of the model is given by
\begin{align}
    \mathcal{L} \supset& f  N^T i \tau_2 \eta^+ E+f^\prime \eta^-N E^c, \nonumber \\
=&f\left\{ \left( N_1 \eta_2^+-N_2 \eta_1^+ \right) E_1^-+\left( N_1\eta_2^0-N_2 \eta_1^0 \right) E^0 \right\} \nonumber\\
&+f^\prime\left\{ \left( N_1 \eta_1^-+N_2 \eta_2^- \right) E^++\left( N_1\eta_2^0+N_2 \eta_1^0 \right) E^{0^c} \right\}.
\end{align}
The contributions to the neutrino mass and magnetic moment are analogous to those discussed in~\autoref{sec:su2L_singlet}. In the $SU(2)_N$ limit, the contribution to the neutrino mass from  $\eta_1^+$ ($\eta_1^0$) cancels against that from  $\eta_2^+$ ($\eta_2^0$). The only notable difference is that, since $\eta_{1,2}^0$ are neutral particles, the corresponding diagrams do not contribute to the neutrino magnetic moment. Because the neutral components contribute to neutrino masses but not to the neutrino magnetic moments, the active-neutrino transition magnetic moments are suppressed by a factor of two in the $SU(2)_L$-doublet scenario relative to the singlet scenario for comparable masses discussed in~\autoref{sec:su2L_singlet}. In addition, LHC constraints impose a lower limit of around $1\,\mathrm{TeV}$ on the mass of the doublet vector-like leptons~\cite{ATLAS:2024mrr}, further limiting the maximum attainable active-neutrino magnetic moment in this scenario. 

Interestingly, this framework naturally provides a viable dark matter candidate: the lightest electrically neutral BSM state can be stable and constitute the dark matter. Stability of the dark matter can be ensured by a $Z_2$ symmetry under which the fields $\phi$, $E$ and $\eta$ fields are odd. This scenario is similar to the standard scotogenic models~\cite{Ma:2006km,Tao:1996vb}
By contrast, the singlet scenario contains no electrically neutral components in $\eta$ or $E$, and therefore has no viable dark matter candidate among these fields.

\subsection{Gauged $SU(2)_N$ realization}
\label{sec:gauged}

In the previous section, we assumed that the $SU(2)_N$ horizontal symmetry acting on the $N_i$ fields is a global symmetry. Soft breaking of this global symmetry, chosen to be the one shown in the Higgs potential of~\autoref{eq:soft}, which in turn is obtained based on the spurion field interactions of~\autoref{eq:Vspurion}, is then necessary for consistency of the model. Without the soft symmetry breaking terms, there would be three massless Goldstone bosons associated with the breaking of $SU(2)_N$ global symmetry to nothing. These Goldstone bosons, which were in thermal equilibrium with the plasma at early times through their Yukawa interactions, will result in dark radiation in the early universe, adding an extra contribution to $N_{\rm eff}$, $\Delta N_{\rm eff} = 12/7$, which is inconsistent with observations. The soft  breaking Lagrangian of~\autoref{eq:soft}, which breaks $SU(2)_N$ explicitly, provides masses which we chose to be of order 100 MeV to these would be Goldstone bosons, enabling their decays into lighter neutrinos and thus avoiding potential cosmological problems.

An alternative way to evade the cosmological problems with Goldstone bosons in an elegant fashion is by gauging the $SU(2)_N$ horizontal symmetry. Here we discuss such a realization of the model and point out the key differences  from the global $SU(2)_N$ scenario. 

First of all, gauging of $SU(2)_N$ requires the introduction of an additional doublet fermion $N^\prime$ with identical gauge properties as the doublet $N$. This is required to cancel the global $SU(2)_N$ Witten anomaly, which requires the number of fermion doublets to be even~\cite{Witten:1982fp}. We assume that the new doublet $N^\prime$ belongs to a secluded sector, which would not affect the neutrino mass and magnetic moment generation mechanism of the global $SU(2)_N$ scenario. The desired seclusion can be achieved by a discrete symmetry. A pair of $SU(2)_N$ singlet fermions, $\nu^{\prime c}_i$, $i=1,2,$ are also introduced into the secluded sector. This enables the generation of masses for these fields via the Yukawa Lagrangian 
\begin{equation}
{\cal L}_{\rm Yuk}' = \tilde{y}_i \nu_i^{\prime c} N^{\prime T} i \tau_2 \phi+ \tilde{y}_i^\prime \nu_i^{\prime c} \phi^\dagger N^\prime + h.c.,
\end{equation}
analogous to the terms in~\autoref{eq:nuc_N_int}. These interactions will generate masses for the $N^\prime$ and $\nu^{\prime c}$ fields once the VEV of $\phi$ shown in~\autoref{eq:VEV-u} is inserted. All three gauge bosons $X^\mu_a~(a=1-3)$ of $SU(2)_N$ will acquire equal masses given by $M_{X^\mu} = g_X u/\sqrt{2}$, where $g_X$ is the $SU(2)_N$ gauge coupling.  With $u=(5-10)$ GeV, $\tilde{y}_i \sim \tilde{y}_i' = {\cal O}(1)$ and $g_X \sim {\cal O}(0.1)$, all fermion fields would acquire masses of order 5 GeV, while the gauge bosons would have masses $\sim {\cal O}(500)$ MeV. Such a mass spectrum does not run into difficulty with big bang cosmology or stellar cooling constraints.

In this scenario, the soft $SU(2)_N$ breaking terms of~\autoref{eq:soft} are not allowed. Consequently, the mass parameter $m_4^2$ appearing in the $\eta^+_{1,2}$ mass matrix of~\autoref{eq:M-eta} will be set to zero. $SU(2)_N$ breaking effects will only appear through $\lambda u^2$ and $\lambda'u^2$ terms of~\autoref{eq:M-eta}.  The discussion of the previous section for the neutrino mass and magnetic moment will go through simply  by setting $m_4^2 = 0$. Benchmark point BP5 of~\autoref{tab:benchmark_points_su2} illustrates this scenario, where large transition magnetic moments are realized. ~\autoref{sec:Q4} is devoted to realizing this mechanism with a discrete $Q_4$ subgroup of $SU(2)_N$. In this case there is no need for a soft breaking term since there are no Goldstone bosons associated with the breaking of discrete symmetries. The benchmark points presented in the $Q_4$ model are equally applicable to the case of gauged $SU(2)_N$ symmetry. 

As for the experimental constraints on heavy neutral leptons $N_i$ in this scenario, they can be produced at colliders through $\nu-N$ mixing. Once produced, the $N_i$ will decay into $\nu + X^\mu$, provided that $N_i$ is heavier than $X^\mu$. Such off-diagonal couplings of $X^\mu$ arise through $\nu-N$ mixing. Note that the $N_i$ fields couple directly with $X^\mu$ while the $\nu_i$ fields do not. The $\nu-N$ mixing terms will induce couplings of the type $\theta_{\nu N} (\overline{N} \gamma_\mu \nu)X^\mu$ and $(\theta_{\nu N}^2 \overline{\nu}\gamma_\mu \nu)X^\mu$ where $\theta_{\nu N}$ denotes the generic $\nu-N$ mixing angle. Thus, the dominant decays of the $N$ fields is $N_i \rightarrow \nu_j + X^\mu \rightarrow \nu_j + \nu_k + \overline{\nu}_l$. Constraints on such invisibly decaying heavy neutral leptons are very weak. As for the gauge bosons $X^\mu$, they are produced in the decays of $N_i$. Once produced, they would decay into invisible channels, which is not constrained much by collider searches. We conclude that the case of gauged $SU(2)_N$ symmetry is very similar to the case of global $SU(2)_N$ as far as the neutrino mass and magnetic moment generation are concerned. One advantage of the gauged scenario is that no soft symmetry breaking is needed. A small price to pay is the introduction of the new fermion doublet $N^\prime$ and the singlet $\nu^{\prime c}$ fields to generate its mass.

\section{Large neutrino magnetic moments from $Q_4$ Symmetry}
\label{sec:Q4}

In this section we show that instead of the $SU(2)_N$ symmetry employed in the previous sections, it is sufficient to use a non-Abelian subgroup of $SU(2)$ which has the property that the magnetic moment operator is a true singlet of the group while the mass operator is not~\cite{Babu:1989px,Leurer:1989hx,Chang:1990uga,Chang:1991ri}. We illustrate this mechanism with the quaternion group $Q_4$ with 8 elements. They group into five irreducible representations: 4 singlets and one doublet. The singlets are denoted as 
$\mathbf{1}^{++},\,\mathbf{1}^{+-},\,\mathbf{1}^{-+},\,\mathbf{1}^{--}$ with the $\mathbf{1}^{++}$ being the identity element. The $\pm$ signs indicate transformations under a discrete $Z_2 \times Z_2$ subgroup. The doublet representation {\bf 2} is pseudo-real and is complex-valued. The tensor product of two doublets decomposes as
\begin{equation}
\mathbf{2} \otimes \mathbf{2}=\mathbf{1}^{++}\oplus \mathbf{1}^{+-}\oplus \mathbf{1}^{-+}\oplus \mathbf{1}^{--}.
\end{equation}
As for the tensor products of singlet irreps, they follow the $Z_2 \times Z_2$ multiplication rules. For example, ${\bf 1^{+-}}\otimes {\bf 1^{-+}} = {\bf 1^{--}}$ and  ${\bf 1^{+-}}\otimes {\bf 1^{+-}} = {\bf 1^{++}}$.

Analogous to the $SU(2)_N$ case, we assume that the scalar fields $\eta$ and $\phi$, along with the singlet fermion $N$, transform as doublets under the $Q_4$ symmetry. The particle content and charge assignments of the model are identical to those given in~\autoref{eq:QN_singlet}. To construct the scalar potential, we first define the following Hermitian bilinears {for $X=(\alpha_1,\,\alpha_2)$ transforming as $\mathbf{2}$ of $Q_4$}:
\begin{align}
O_X&\equiv \alpha_1^*\alpha_2+\alpha_2^*\alpha_1 \sim \mathbf{1}^{+-},\\
P_X&\equiv i(\alpha_1^*\alpha_2-\alpha_2^*\alpha_1 )\sim \mathbf{1}^{--},\\
Q_X &\equiv \left| \alpha_1 \right|^2-\left| \alpha_2 \right|^2 \sim \mathbf{1}^{-+},\\
R_X &\equiv \left| \alpha_1 \right|^2+\left| \alpha_2 \right|^2 \sim \mathbf{1}^{++}.
\end{align} 
In addition, the complex holomorphic bilinears
\begin{align}
S_X& \equiv \alpha_1^2+\alpha_2^2\sim \mathbf{1}^{--},\\
T_X& \equiv \alpha_1^2-\alpha_2^2\sim \mathbf{1}^{+-},\\
U_X& \equiv \alpha_1 \alpha_2 \sim \mathbf{1}^{-+},
\end{align}
can also contribute to the scalar potential. In terms of these bilinears, the scalar potential involving $H,\,\phi,\,\eta$ fields takes the form:
\begin{align}
    V_{\rm{scalar}}=&-m^2_H R_H-m^2_\phi R_\phi+m^2_\eta R_\eta+\lambda_{R_H} R_H^2+\lambda_{R_{H\phi}} R_H R_\phi+\lambda_{R_{H\eta}} R_H R_\eta \nonumber\\ &+\sum_{X\in\left\{ \phi,\eta \right\}}\left( \lambda_{O_X}O_X^2+\lambda_{P_X}P_X^2+\lambda_{Q_X}Q_X^2+\lambda_{R_X}R_X^2 \right)+\lambda_{O_{\phi\eta}}O_\phi O_\eta\nonumber\\
&+\lambda_{P_{\phi\eta}}P_\phi P_\eta+\lambda_{Q_{\phi\eta}}Q_\phi Q_\eta+\lambda_{R_{\phi\eta}}R_\phi R_\eta+\frac 12\left( \lambda_{S_\phi}S_\phi^2+\lambda_{T_\phi}T_\phi^2+\lambda_{U_\phi}U_\phi^2+\rm{h.c} \right)\nonumber\\
&+\lambda_{U_\eta}U_\eta U_\eta^*+\frac 12\left( \lambda_{SP_{\phi\eta}}S_\phi P_\eta+\lambda_{TO_{\phi\eta}}T_\phi O_\eta+\lambda_{UQ_{\phi\eta}}U_\phi Q_\eta+\rm{h.c} \right)\nonumber\\
&+\frac 12\left( \lambda_{SP_{\phi\phi}}S_\phi P_\phi+\lambda_{TO_{\phi\phi}}T_\phi O_\phi+\lambda_{UQ_{\phi\phi}}U_\phi Q_\phi+\rm{h.c} \right).
\label{eq:VQ4}
\end{align}
Note the absence of any soft $Q_4$ breaking terms. Unlike in the global $SU(2)_N$ model where soft breaking terms were necessary to give masses to the would-be Goldstone bosons, here $Q_4$ being a discrete symmetry, there are no Goldstone bosons present.

The potential in~\autoref{eq:VQ4} has enough freedom so that the quartic couplings can be chosen to ensure that  all scalar components of $\phi$ have masses above $100\,\rm{MeV}$, thereby evading the $N_{\rm{eff}}$ constraints from cosmology. The fermion Yukawa interactions remain identical to those in the $SU(2)_N$ scenario given in~\autoref{eq:nuc_N_int}. To simplify the analysis and presentation, we consider the case in which the $Q_4$ symmetry is broken by the vacuum expectation value $\left\langle \phi \right\rangle=(0 ~u)$, analogous to~\autoref{eq:VEV-u}. Unlike in the $SU(2)_N$ model, this choice is not possible by any symmetry rotation. However, this choice can be supported if certain conditions on the quartic couplings are satisfied:
\begin{equation}
\rm{Re}(2\lambda_{TO_{\phi\phi}}+\lambda_{UQ_{\phi\phi}})=0, \quad \quad
\rm{Re}(\lambda_{SP_{\phi\phi}})+2\rm{Im}(\lambda_{UQ_{\phi\phi}})=0,\quad \quad
\rm{Im}( \lambda_{S_\phi}+\lambda_{T_\phi})=0.
\end{equation}
With this choice of the $\phi$ VEV, it turns out that the phenomenological discussions of the $Q_4$ model can be mapped to those of the $SU(2)_N$ model.
Denoting $J_1=\rm{Re}(\phi_1)/\sqrt{2}$, $J_2=\rm{Im}(\phi_1)/\sqrt{2}$ and $J_3=\rm{Im}(\phi_2)/\sqrt{2}$, the masses of the would-be Goldstone bosons are approximately given by,
\begin{align}
M^2_{J_1}&\approx\left( 4 \lambda_{O_\phi}-4\lambda_{Q_\phi}-4\rm{Re}(\lambda_{T_\phi})+\rm{Re}(\lambda_{U_\phi}) \right)u^2, \nonumber\\
M^2_{J_2}&\approx\left( 4 \lambda_{P_\phi}-4\lambda_{Q_\phi}-4\rm{Re}(\lambda_{S_\phi})-\rm{Re}(\lambda_{U_\phi}) \right)u^2, \nonumber\\
M^2_{J_3}&\approx 4\left( -\rm{Re}(\lambda_{S_\phi})-\rm{Re}(\lambda_{T_\phi}) \right)u^2,
\end{align}
where we have not displayed the $J_\alpha-J_\beta$ mixing terms. Inclusion of such mixings do not make any of the $J_\alpha$ massless. 
The quartic couplings can be chosen such that the mass of each would-be Goldstone boson is above $100\,\rm{MeV}$.

The quartic couplings $\lambda_{Q_{\phi \eta}}$ and $\lambda_{TO_{\phi \eta}}$ induce mass-spliting and mixing of the charge scalars $\eta_1^+$ and $\eta_2^+$. In the basis $(\eta_1^+, \eta_2^+)$, the corresponding mass matrix is provided by:
\begin{equation}
M^2_{\eta_1 \eta_2}=\begin{pmatrix}
\tilde{m}^2_\eta+[\lambda_{O_{\phi \eta}}+\lambda_{Q_{\phi \eta}}]u^2 & \quad \lambda_{TO_{\phi \eta}} u^2 \\
\lambda_{TO_{\phi \eta}} u^2 & \quad \tilde{m}^2_\eta+[\lambda_{O_{\phi \eta}}-\lambda_{Q_{\phi \eta}}]u^2
\end{pmatrix},
\label{eq:meta_Q4}
\end{equation}
where $\tilde{m}^2=m^2_\eta+\lambda_{R_{H\eta}}v^2$.
The mass eigenstates $\eta_A^+$ and $\eta_B^+$ are obtained through the following rotation:
\begin{equation}
\eta_A^+=c_\theta \eta_1^+-s_\theta \eta_2^+, \quad \quad
\eta_B^+=s_\theta\, \eta_1^++c_ \theta \eta_2^+,
\end{equation}
where the mixing angle is given by $\tan (2 \theta)= \lambda_{TO_{\phi \eta}}/\lambda_{Q_{\phi \eta}}$.  Note that~\autoref{eq:meta_Q4} has a similar structure as~\autoref{eq:M-eta} with the condition that $m_4^2 = 0$. Since the soft $SU(2)_N$ breaking term $m_4^2=0$ in~\autoref{eq:meta_Q4}, the discussion of this model can equally apply to the gauged $SU(2)_N$ model discussed in~\autoref{sec:gauged}.

\begin{figure*}[!tb]
    \centering
\includegraphics[width=0.45\textwidth]{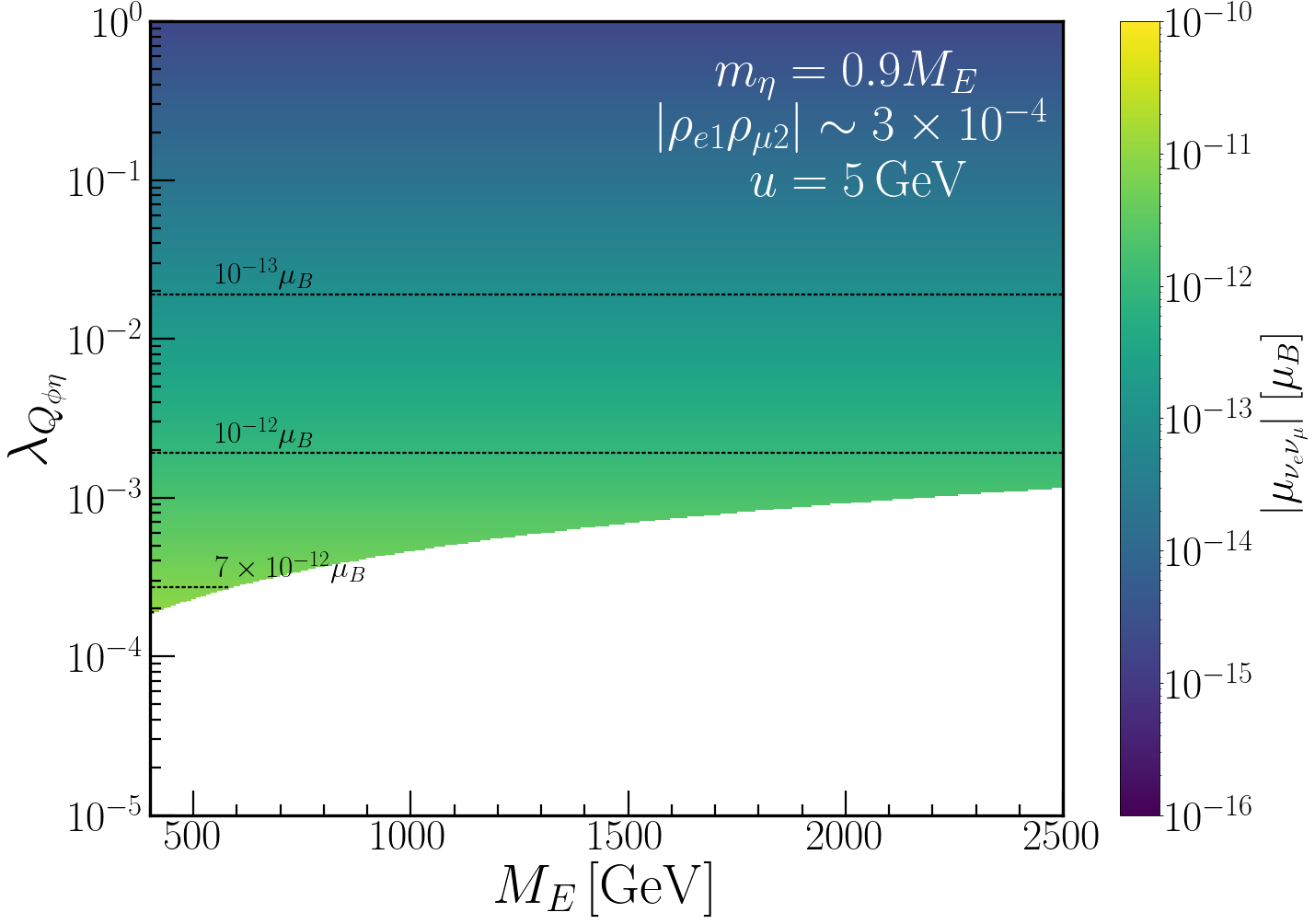}
\includegraphics[width=0.45\textwidth]{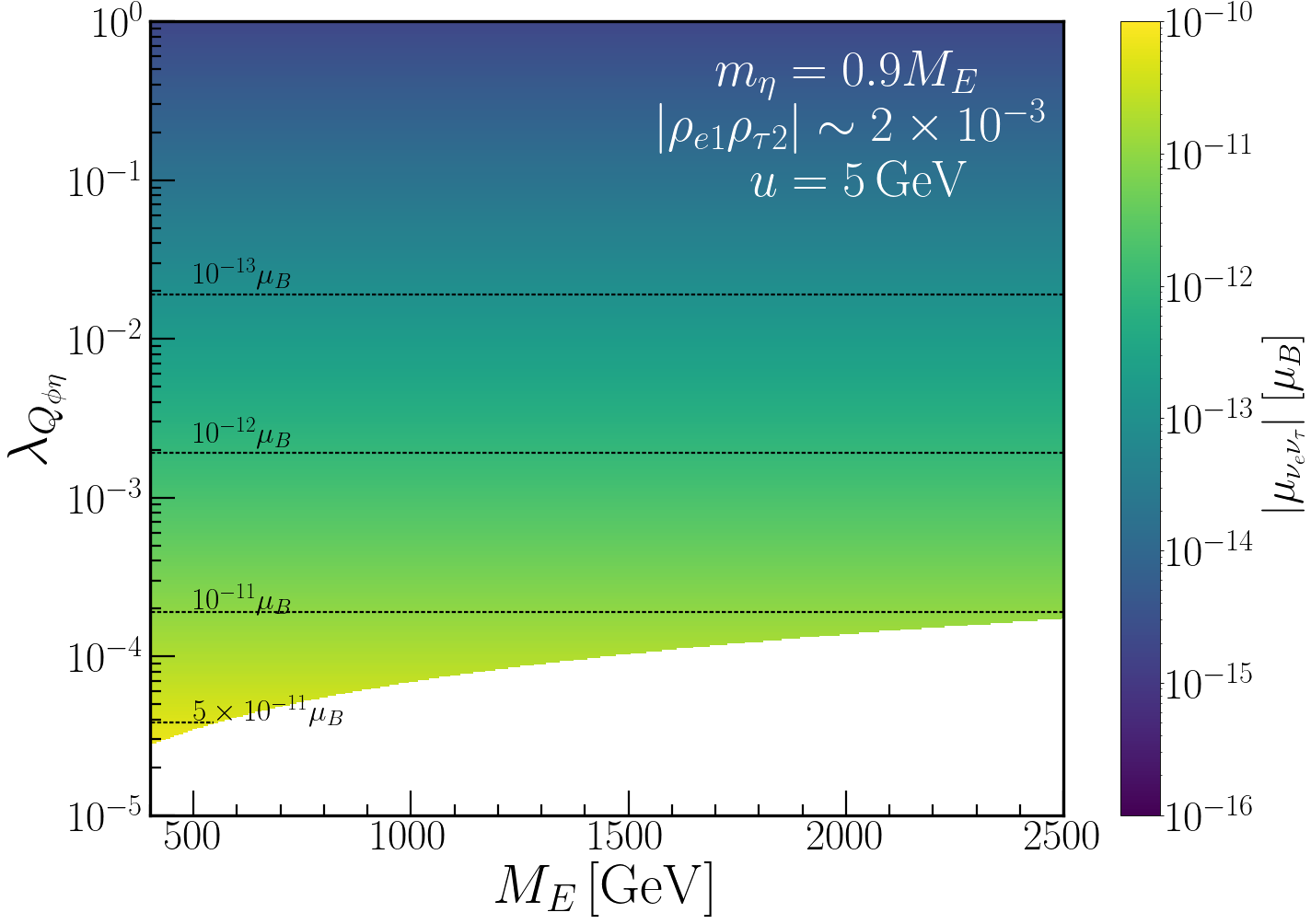}
    \caption{ The mass of the vector-like lepton $M_E$ versus quartic coupling $\lambda_{Q_{\phi \eta}}$, colour-coded by the neutrino magnetic moment  $\mu_{\nu_e \nu_\mu}$ (left panel) and $\mu_{\nu_e \nu_\tau}$ (right panel). The coloured points correspond to parameter space satisfying the correct order of magnitude for the observed neutrino mass, $m_\nu\sim 5 \times 10^{-11}\,\rm{GeV}$. The white region corresponds to parameter points for which the generated neutrino mass is smaller than the observed value. We fix $u=5~\mathrm{GeV}$ and $\lambda_{TO_{\phi\eta}}=\lambda_{Q_{\phi\eta}}$, and choose the sterile-active mixing parameters such that $\left|\rho_{e1}\rho_{\mu 2}\right|\sim 3\times10^{-4}$ (left panel) and $\left|\rho_{e1}\rho_{\tau 2}\right|\sim 2\times10^{-3}$ (right panel). The Yukawa couplings $f$ and $f^\prime$ are varied to reproduce the observed neutrino mass scale.}
    \label{fig:singlet_mE_L_Q4}
\end{figure*}
For comparison with $SU(2)_N$ scenario, we present in~\autoref{fig:singlet_mE_L_Q4} the parameter space in the $M_E$–$\lambda_{Q_{\phi\eta}}$ plane, color-coded by the neutrino magnetic moment  $\mu_{\nu_e \nu_\mu}$ (left panel) and $\mu_{\nu_e \nu_\tau}$ (right panel) for the parameter points exhibiting the correct order of neutrino mass, $m_\nu\sim 5 \times 10^{-11}\,\rm{GeV}$. We fix $\lambda_{TO_{\phi\eta}}=\lambda_{Q_{\phi\eta}}$, while other parameters are chosen identical to those in~\autoref{fig:singlet_mE_L}. 
We observe that the $Q_4$ scenario allows for somewhat  larger active neutrino magnetic moments compared to the $SU(2)_N$ scenario. This is primarily because the charged scalar mass splitting in the $ Q_4$ scenario arises solely from the quartic coupling, whereas in the $SU(2)_N$ scenario, both the quartic coupling and the soft-breaking parameter $m_4^2$ induce the mass splitting. Consequently, for comparable quartic-coupling values, the $Q_4$ scenario generates a larger magnetic moment, assuming no fine-tuned cancellations.

\begin{table}
\centering
\begin{tabular}{ c p{2.2cm}  p{2.2cm} p{2.2cm} p{2.2cm} p{2.2cm}   }
\toprule[1pt]
\toprule[1pt]
& BP6  &BP7 & BP8& BP9  \\
\cmidrule[0.5pt]{2-5}
$M_E\,[\mathrm{GeV}]$& $450$& $400$& $400$& $400$\\
$\tilde{m}_{\eta}\,[\mathrm{GeV}]$& $500$& $450$& $450$& $450$\\
$\lambda_{Q_{\phi \eta}}$, $\lambda_{TO_{\phi\eta}}$, $\lambda_{O_{\phi \eta}}$&  $3\times 10^{-4}$& $9.5\times 10^{-5}$&  $3 \times 10^{-4}$& $10^{-4}$ \\
$f, \,\, f^\prime$&  $\sqrt{2}$& $\sqrt{2}$ &$\sqrt{2}$& $\sqrt{2}$\\
$u\,[\rm{GeV}]$&  $5$& $6$ &$5$& $6$\\
\hline
$\sin^2\theta_{12}$& $0.2871$& $0.2879$ & $0.3079$& $0.3087$ \\
$\sin^2\theta_{13}$& $0.0219$&  $0.0220$ & $0.0224$& $0.0224$ \\
$\sin^2\theta_{23}$& $0.5611$& $0.5835$& $0.5623$& $0.5811$ \\
$\delta_{\mathrm{CP}}$&  $178.4^\circ$& $177.0^\circ$& $289.3^\circ$ & $294.1^\circ$\\
$\Delta m_{21}^2/10^{-5}\mathrm{eV}$&  $7.7403$& $7.729$& $ 7.489$& $7.497$ \\   
$\Delta m_{31}^2/10^{-3}\mathrm{eV}$ [NO]& $2.5464$& $2.5074$&  - &  - \\
$\Delta m_{23}^2/10^{-3}\mathrm{eV}$ [IO]&  -& -& $2.509$& $2.477$\\
\hline
$\left| \mu_{e\mu} /\mu_B\right|$& $2.62 \times 10^{-12}$& $5.91 \times 10^{-12}$& $8.43 \times 10^{-12}$& $2.45 \times 10^{-11}$ \\
$\left| \mu_{e\tau} /\mu_B\right|$& $1.41 \times 10^{-12}$& $3.06 \times 10^{-12}$& $9.56 \times 10^{-12}$& $2.89\times 10^{-11}$\\
$\left| \mu_{\mu \tau}/\mu_B \right|$& $4.52\times 10^{-12}$& $9.81\times 10^{-12}$& $1.92 \times 10^{-12}$& $5.75 \times 10^{-12}$\\
\hline
$\chi^2$& $1.24$& $1.43$& $0.007$& $0.997$\\
\bottomrule[1pt]
\bottomrule[1pt]
\end{tabular}
\caption{The benchmark point fits for the neutrino oscillation data and associated neutrino magnetic moment for the $Q_4$ realization of the mechanism. Here NO and IO refer to the normal and inverted orderings of neutrino masses.}
\label{tab:benchmark_points_Q4}
\end{table}

In~\autoref{tab:benchmark_points_Q4}, we present the benchmark fit to the neutrino oscillation data, with the corresponding $\nu-N$ mixing matrix $\rho$ matrix given in~\autoref{sec:rhomat}. Active neutrino transition magnetic moments of $\mathcal{O}(10^{-11}\,\mu_B)$ can be achieved for quartic couplings below $10^{-4}$. However, as illustrated in~\autoref{fig:singlet_mE_L_Q4}, if the quartic couplings are significantly smaller than $10^{-4}$, the resulting neutrino masses become too small to reproduce the observed neutrino oscillation data. This places an upper bound on the maximum transition magnetic moment attainable in the model.
\section{Summary}
\label{sec:summ}

Neutrino magnetic moments in the range of $\mu_\nu = (10^{-12}-10^{-11}) \mu_B$ can have significant impact on neutrino scattering experiments, stellar evolution dynamics, as well as early universe cosmology. However, in generic models of neutrino mass, the magnetic moment is proportional to the neutrino mass, making it well below experimental sensitivity. New symmetries acting on the neutrino sector can decouple the magnetic moment operator from the mass operator, enabling large and observable transition magnetic moments among active neutrinos. In this paper, we have proposed a novel $SU(2)_N$ horizontal symmetry which achieves this in the context of the inverse seesaw mechanism for neutrino masses. This framework utilizes two types of SM singlet neutrinos $(\nu^c,\,N)$. Our proposal assigns the $N$ fields to be a doublet of $SU(2)_N$ while the $\nu^c$ fields are singlets. In the $SU(2)_N$ symmetric limit, the masses of $N$ fields vanish, but their magnetic moments do not. This magnetic moment is transferred to the active neutrinos via $\nu-N$ mixing. Transition moments among active neutrinos as large as $10^{-11} \mu_B$ can be realized in this framework without running afoul with large neutrino masses. The small Majorana masses of the $N$ fields arise only as one-loop radiative corrections, which provides a natural explanation for the small neutrino masses in the inverse seesaw framework.

The $SU(2)_N$ symmetry may be a genuine gauge symmetry, or a softly broken global symmetry, with the soft breaking needed to give masses to would-be Goldstone bosons. We have also shown that a discrete non-Abelian subgroup of $SU(2)_N$, the quaternion group $Q_4$, can also realize large neutrino magnetic moments via this mechanism without the need for soft breaking terms. 

In addition to directly testing neutrino transition magnetic moments of the order $(10^{-12}-10^{-11})\mu_B$, the proposed models can also be tested by the observation of charged fermions and scalars at colliders. The minimal model predicts a doublet of charged scalars $(\eta_1^+, \eta_2^+)$ with nearly degenerate masses and an $SU(2)_L$ singlet vector-like lepton $E$ with masses of order TeV. We have also explored a scenario where these new charged particles are $SU(2)_L$ doublets, rather than singlets, in which case there is a natural candidate for dark matter, either a neutral fermion or a neutral scalar from these multiplets.

\section*{Acknowledgments}
The work of KSB and AK are supported in part by US Department of Energy Grant Number DE-SC 0016013.  Some computing for this project was performed at the High Performance Computing Center at Oklahoma State University, supported in part through the National Science Foundation grant OAC-1531128. AK is supported by the National Natural Science Foundation of China (grant No. E4146602), and the Fundamental Research Funds for the Central Universities (grant No. E4EQ6605X2 and E5ER6601A2).

\appendix
\section{$\rho$ mixing matrices for benchmark points}
\label{sec:rhomat}
The mixing matrix $\rho$ associated with the bechmark points for $SU(2)_N$ scenerio presented in~\autoref{tab:benchmark_points_su2}.
\begin{itemize}
\item Benchmark point 1
\begin{align}
\rho=\begin{pmatrix}
\phantom{+}2.1395 \times 10^{-4} & \hspace{15pt} -1.4435 \times 10^{-6} \\
-4.3674 \times 10^{-3} & \hspace{15pt} \phantom{+}1.2519 \times 10^{-2} \\
-9.3028 \times 10^{-3} & \hspace{15pt} \phantom{+}5.6282 \times 10^{-3}
\end{pmatrix}
+i
\begin{pmatrix}
\phantom{+}4.0348 \times 10^{-3} & \hspace{15pt} \phantom{+}6.1462 \times 10^{-4} \\
-3.7187 \times 10^{-4} & \hspace{15pt} -7.1965 \times 10^{-5} \\
-9.8401 \times 10^{-4} & \hspace{15pt} -1.0713 \times 10^{-3}
\end{pmatrix}
\end{align}
\item Benchmark point 2
\begin{align}
\rho=\begin{pmatrix}
-4.4063 \times 10^{-4} & \hspace{15pt} \phantom{+}5.4908 \times 10^{-3} \\
-1.3869 \times 10^{-2} & \hspace{15pt} -3.2963 \times 10^{-3} \\
-2.7624 \times 10^{-3} & \hspace{15pt} -1.2293 \times 10^{-2}
\end{pmatrix}
+i
\begin{pmatrix}
-1.0886 \times 10^{-3} & \hspace{15pt} -1.3136 \times 10^{-3} \\
-6.9600 \times 10^{-3} & \hspace{15pt} \phantom{+}6.5717 \times 10^{-3} \\
-5.8238 \times 10^{-3} & \hspace{15pt} \phantom{+}5.8278 \times 10^{-3}
\end{pmatrix}
\end{align}
\item Benchmark point 3
\begin{align}
\rho=\begin{pmatrix}
-3.0896 \times 10^{-3} & \hspace{15pt} -6.8344 \times 10^{-3} \\
\phantom{+}6.6816 \times 10^{-3} & \hspace{15pt} -1.4917 \times 10^{-3} \\
-1.1340 \times 10^{-3} & \hspace{15pt} -1.6998 \times 10^{-3}
\end{pmatrix}
+i
\begin{pmatrix}
-2.8949 \times 10^{-3} & \hspace{15pt} -1.6996 \times 10^{-2} \\
-5.5287 \times 10^{-3} & \hspace{15pt} -5.7313 \times 10^{-4} \\
-9.5245 \times 10^{-3} & \hspace{15pt} \phantom{+}5.5368 \times 10^{-3}
\end{pmatrix}
\end{align}
\item Benchmark point 4
\begin{align}
\rho=\begin{pmatrix}
-5.7510 \times 10^{-3} & \hspace{15pt} -2.3907 \times 10^{-2} \\
\phantom{+}9.0616 \times 10^{-3} & \hspace{15pt} -5.8081 \times 10^{-3} \\
-7.2694 \times 10^{-3} & \hspace{15pt} \phantom{+}1.1884 \times 10^{-2}
\end{pmatrix}
+i
\begin{pmatrix}
-7.5553 \times 10^{-3} & \hspace{15pt} -1.0548 \times 10^{-2} \\
\phantom{+}2.8179 \times 10^{-3} & \hspace{15pt} \phantom{+}1.5983 \times 10^{-3} \\
-5.2520 \times 10^{-3} & \hspace{15pt} -3.5857 \times 10^{-3}
\end{pmatrix}
\end{align}
\item Benchmark point 5
\begin{align}
\rho=\begin{pmatrix}
\phantom{+}5.2062 \times 10^{-4} & \hspace{15pt} \phantom{+}1.2323 \times 10^{-3} \\
\phantom{+}8.3717 \times 10^{-5} & \hspace{15pt} \phantom{+}1.5405 \times 10^{-2} \\
\phantom{+}2.3084 \times 10^{-5} & \hspace{15pt} \phantom{+}6.4913 \times 10^{-3}
\end{pmatrix}
+i
\begin{pmatrix}
-5.6715 \times 10^{-3} & \hspace{15pt} -3.7038 \times 10^{-5} \\
\phantom{+}7.3815 \times 10^{-3} & \hspace{15pt} -1.7729 \times 10^{-4} \\
\phantom{+}1.3523 \times 10^{-2} & \hspace{15pt} \phantom{+}5.7904 \times 10^{-5}
\end{pmatrix}
\end{align}
\end{itemize}

The mixing matrix $\rho$ associated with the bechmark points for $Q_4$ scenerio presented in~\autoref{tab:benchmark_points_Q4}.
\begin{itemize}
\item Benchmark point 6
\begin{align}
\rho=\begin{pmatrix}
-8.5712 \times 10^{-4} & \hspace{15pt} \phantom{+}1.1795 \times 10^{-3} \\
\phantom{+}9.0844 \times 10^{-5} & \hspace{15pt} \phantom{+}1.5909 \times 10^{-2} \\
\phantom{+}3.7768 \times 10^{-5} & \hspace{15pt} \phantom{+}6.2879 \times 10^{-3}
\end{pmatrix}
+i
\begin{pmatrix}
-5.6086 \times 10^{-3} & \hspace{15pt} -4.3842 \times 10^{-5} \\
\phantom{+}7.5146 \times 10^{-3} & \hspace{15pt} -2.8461 \times 10^{-4} \\
\phantom{+}1.3314 \times 10^{-2} & \hspace{15pt} \phantom{+}5.1726 \times 10^{-5}
\end{pmatrix}
\end{align}
\item Benchmark point 7
\begin{align}
\rho=\begin{pmatrix}
\phantom{+}7.9843 \times 10^{-4} & \hspace{15pt} -1.6399 \times 10^{-4} \\
-9.4640 \times 10^{-4} & \hspace{15pt} -4.7420 \times 10^{-3} \\
\phantom{+}1.8135 \times 10^{-2} & \hspace{15pt} \phantom{+}3.6377 \times 10^{-3}
\end{pmatrix}
+i
\begin{pmatrix}
-1.0404 \times 10^{-2} & \hspace{15pt} \phantom{+}4.9773 \times 10^{-3} \\
\phantom{+}4.8422 \times 10^{-3} & \hspace{15pt} \phantom{+}2.4080 \times 10^{-2} \\
\phantom{+}9.0585 \times 10^{-3} & \hspace{15pt} \phantom{+}1.8372 \times 10^{-3}
\end{pmatrix}
\end{align}
\item Benchmark point 8
\begin{align}
\rho=\begin{pmatrix}
\phantom{+}8.1896 \times 10^{-3} & \hspace{15pt} \phantom{+}8.9922 \times 10^{-3} \\
-6.5109 \times 10^{-5} & \hspace{15pt} \phantom{+}5.8026 \times 10^{-3} \\
-1.9901 \times 10^{-4} & \hspace{15pt} -4.9275 \times 10^{-3}
\end{pmatrix}
+i
\begin{pmatrix}
-1.0517 \times 10^{-2} & \hspace{15pt} \phantom{+}1.6123 \times 10^{-4} \\
\phantom{+}7.1042 \times 10^{-3} & \hspace{15pt} -1.5300 \times 10^{-3} \\
-1.1089 \times 10^{-2} & \hspace{15pt} \phantom{+}6.1527 \times 10^{-4}
\end{pmatrix}
\end{align}
\item Benchmark point 9
\begin{align}
\rho=\begin{pmatrix}
\phantom{+}2.8230 \times 10^{-2} & \hspace{15pt} \phantom{+}1.3505 \times 10^{-2} \\
\phantom{+}2.4152 \times 10^{-3} & \hspace{15pt} -6.3905 \times 10^{-3} \\
-3.3243 \times 10^{-4} & \hspace{15pt} \phantom{+}3.0064 \times 10^{-3}
\end{pmatrix}
+i
\begin{pmatrix}
\phantom{+}1.0153 \times 10^{-2} & \hspace{15pt} \phantom{+}2.8540 \times 10^{-3} \\
\phantom{+}6.2552 \times 10^{-3} & \hspace{15pt} -8.5522 \times 10^{-3} \\
-1.4916 \times 10^{-2} & \hspace{15pt} \phantom{+}8.8772 \times 10^{-3}
\end{pmatrix}
\end{align}
\end{itemize}


\end{sloppypar}
\bibliographystyle{utphys}

\bibliography{reference}
\end{document}